\documentclass[aps,prl,twocolumn,longbibliography,superscriptaddress,floatfix,10pt]{revtex4-2}
\usepackage[utf8]{inputenc}
\usepackage{amssymb,amsfonts,amsmath}
\usepackage{graphicx}
\usepackage{bm}
\usepackage{color}
\usepackage{hyperref}
\hypersetup{colorlinks=true,citecolor=blue,urlcolor=blue,linkcolor=blue}

\newcommand{\bs}[1]{\boldsymbol{#1}}

\newif\ifdraftnotes
\draftnotestrue

\begin{document}

\title{Magnon thermal Hall transport beyond the skyrmion crystal}

\author{H. Diego Rosales}
\affiliation{Instituto de F\'isica de L\'iquidos y Sistemas Biol\'ogicos (IFLYSIB), UNLP-CONICET, La Plata, Argentina and Departamento de F\'isica, Facultad de Ciencias Exactas, Universidad Nacional de La Plata, c.c. 16, suc. 4, 1900 La Plata, Argentina.}
\affiliation{Departamento de Ciencias B\'asicas, Facultad de Ingenier\'ia, UNLP, 1900 La Plata, Argentina}
\email{rosales@fisica.unlp.edu.ar}
\author{Roberto E. Troncoso}
\affiliation{Instituto de Alta Investigaci\'on, Universidad de Tarapac\'a, Casilla 7D, Arica, Chile}
\email{r.troncoso.c@gmail.com}

\begin{abstract}
Magnon thermal Hall transport in skyrmion crystals is understood through the Berry curvature of Bloch bands, a picture that requires periodicity. Actual skyrmion arrays, however, are not perfect crystals: pinning and dilution destroy their order while the skyrmions survive. Here we compute the thermal Hall conductivity of disordered skyrmions directly in real space within the kernel-polynomial method, and measure their crystalline order and topological charge. The three are lost at distinct disorder strengths. The Hall response survives the melting of the crystal almost intact, and then collapses while the topological charge stays locked: a crystal is not needed, and topology alone does not protect the transport. In clean arrays the response grows fivefold as the field dilutes the skyrmions, scaling as their inverse density: {the magnon spectrum exhibits a Landau-like organization in the emergent field}, and a parameter-free estimate {reproduces the computed conductivity within a few percent}. The topological charge sets the emergent field; the coherence of magnon motion in that field sets how much of it reaches the heat current. Our findings show that magnon transport survives the loss of crystalline order, a prerequisite for skyrmion-based ultrahigh-density data and logic technologies.
\end{abstract}

\maketitle
In magnetic insulators, magnons carry heat without carrying charge, and broken time-reversal symmetry allows them to produce a thermal Hall effect~\cite{Onose2010,Matsumoto2011b}. In collinear magnets the response comes from the Berry curvature of the magnon bands, which acts as a magnetic field in momentum space~\cite{Mook2014,albarracin2021chiral}. In noncoplanar textures the scalar spin chirality acts instead as an emergent magnetic field in real space that deflects the magnons~\cite{VanHoogdalem2013}; a single skyrmion scatters them asymmetrically, and a finite skyrmion density is predicted to produce a topological magnon Hall effect~\cite{Schutte2014}. 

\begin{figure}[!t]
\includegraphics[width=\columnwidth]{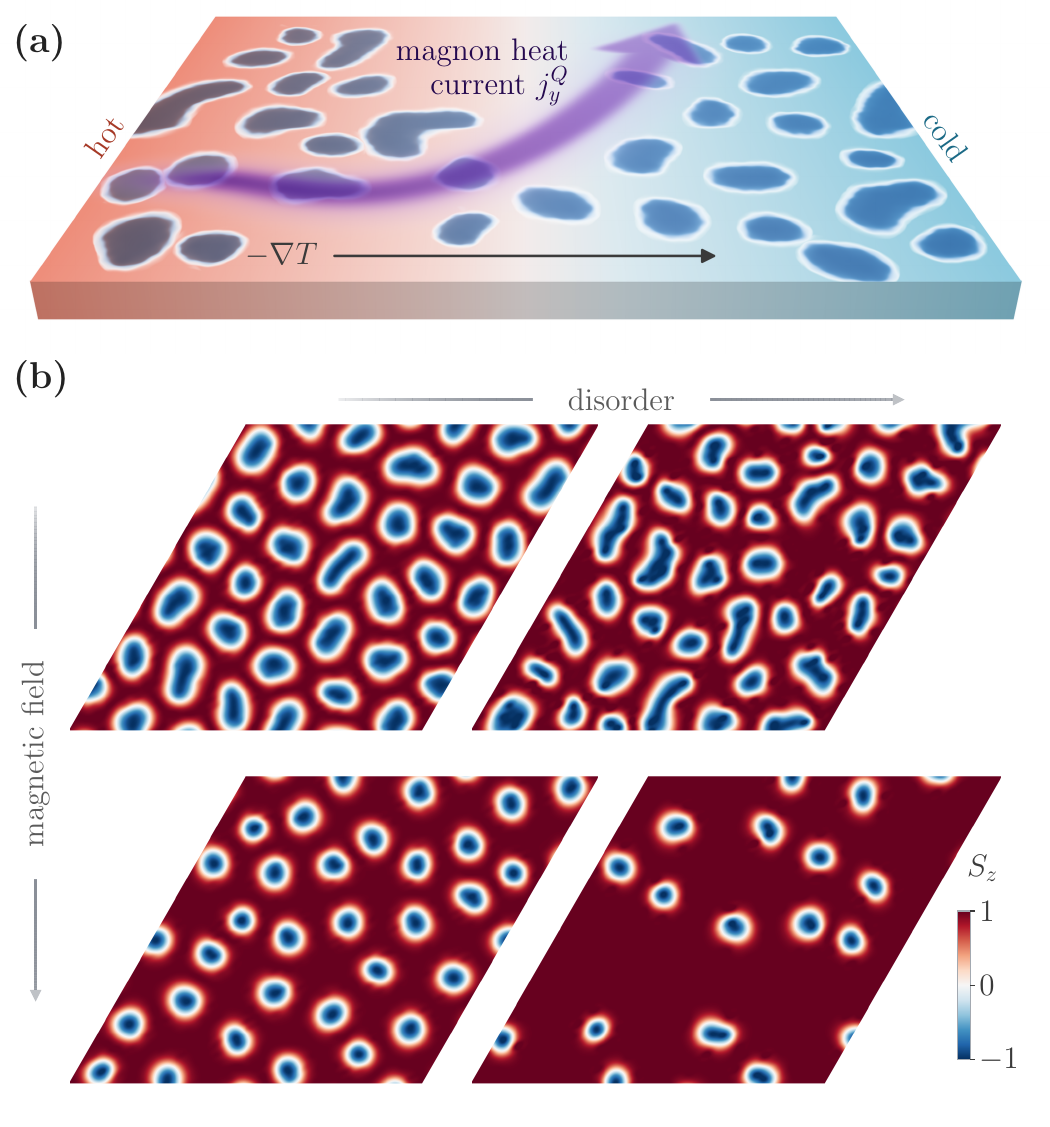}
\caption{(a) Schematic of the magnon thermal Hall effect in a skyrmion slab. A temperature gradient $-\nabla T$ drives a magnon current that skyrmions deflect transversally. (b) Relaxed spin textures on a $54\times54$ triangular lattice with $20\%$ impurity sites, one disorder realization per panel. Field increases down the rows 
and disorder across the columns.}
\label{fig:textures}
\end{figure}

In a periodic skyrmion crystal (SkX) the two pictures meet: coherent propagation through the texture produces magnon Bloch bands with Berry curvature and Chern numbers~\cite{VanHoogdalem2013,diazPRB2020}, the resulting thermal Hall response~\cite{Mook2017,Kim2019,NakataKim2021} has been observed in GaV$_4$Se$_8$~\cite{Akazawa2022}, and inelastic neutron scattering on MnSi has revealed the finely spaced magnon bands expected from Landau quantization in the emergent field~\cite{Weber2022}.

Real skyrmion arrays, however, are rarely crystals. Pinning, thermal fluctuations, field-driven dilution and frustration all degrade their order~\cite{Reichhardt2022,rosales2023skyrmion,gomez2024chiral,Iroulart2024,Karube2018,Hoshino2018,Gilbert2019}. In weakly pinned films, thermal fluctuations can melt the lattice into a skyrmion liquid~\cite{Zazvorka2019,Mansell2022} through a hexatic phase~\cite{Huang2020,Gruber2025}. Under quenched disorder, skyrmions form amorphous~\cite{Reichhardt2015,Silva2014} or glassy~\cite{Hoshino2018,Chudnovsky2018,Reichhardt2019,Rajeswari2015} arrangements instead of a lattice. In these arrays, translational and bond-orientational order are lost at weaker disorder than the topological charge, which stays nearly locked over a wide ``topological buffer''~\cite{Su2026}. {Once periodicity is lost, conventional Bloch-band Chern numbers are no longer directly applicable}; magnon states diagnosed as topological by the bosonic Bott index survive moderate disorder and are lost at stronger disorder~\cite{WangPRL2020,Rosales2024}. What this means for the magnon thermal Hall effect is much less clear. It is well understood in the two ordered limits, as a band-topological response in perfect crystalline arrays~\cite{Mook2017,Kim2019,NakataKim2021,Akazawa2022} and as skew scattering from isolated skyrmions in clean magnets~\cite{Schutte2014,Iwasaki2014}, it remains largely unexplored in the presence of disorder, from disordered arrays to the very dilute regime of only a few skyrmions. A key issue is whether the thermal Hall response is tied to one of the forms of order discussed above (translational, bond-orientational, topological-charge or magnon-topological), each lost at a different disorder strength, or instead has its own characteristic scale~\cite{Chatzichrysafis2025}.

In this Letter, we compute the magnon thermal Hall conductivity of disordered skyrmion textures [Fig.~\ref{fig:textures}(a)] using a real-space kernel polynomial method (KPM), which requires neither diagonalization nor Bloch momentum~\cite{KPM-RMP2006}. On the same textures, we measure the translational order, the bond-orientational order, and the topological charge. We find three distinct disorder scales: the Hall response survives the loss of crystalline order almost intact and decays only at a larger disorder strength, where the topological charge is still conserved. In the clean limit, the response grows fivefold as the field dilutes the array, scaling as the inverse skyrmion density, which we trace to the Landau quantization of magnons in the emergent field, observed spectroscopically in MnSi~\cite{Weber2022}.

\emph{Model and textures.}-- 
We consider classical spins $\mathbf S_{\mathbf r}$ of unit length on a triangular lattice of $L\times L$ sites,
\begin{align}
\mathcal{H}= -\sum_{\langle \mathbf{r},\mathbf{r}'\rangle}&\left[ J\,\mathbf{S}_{\mathbf{r}}\cdot\mathbf{S}_{\mathbf{r}'} -\mathbf{D}_{\mathbf{r}\mathbf{r}'}\cdot \left(\mathbf{S}_{\mathbf{r}}\times\mathbf{S}_{\mathbf{r}'}\right) \right] \nonumber\\
&\qquad-K_{\mathrm{imp}}\sum_{\mathbf{r}\in\Omega} \left(S_{\mathbf{r}}^{z}\right)^2 -h_z\sum_{\mathbf{r}}S_{\mathbf{r}}^{z},
\label{eq:spin-model}
\end{align}
with the nearest-neighbor ferromagnetic exchange $J>0$ and interfacial Dzyaloshinskii--Moriya coupling $\mathbf D_{\mathbf r\mathbf r'}=D\,\hat{\mathbf z} \times\hat{\mathbf d}_{\mathbf r\mathbf r'}$, where $\hat{\mathbf d}_{\mathbf r\mathbf r'}$ is the unit vector along the bond, and $h_z$ is a Zeeman field along the $z$ axis. Hereafter we set $J=D=1$, so that $h_z$, $K_{\rm imp}$ and $k_BT$ are measured in units of $J$. Without disorder, the ground state is a helix for $h_z\lesssim0.28$, a N\'eel SkX with one skyrmion per $9\times9$ cell up to $h_z\simeq0.95$, and the polarized state at higher field~\cite{Rosales2024}. Disorder enters as an easy-axis anisotropy $K_{\rm imp}$ on a random subset $\Omega$ of 20\% of the sites, a time-reversal-invariant model of local anisotropy variations that pins skyrmions~\cite{Chudnovsky2018}. Textures [Fig.~\ref{fig:textures}(b)] are obtained by simulated annealing followed by a zero-temperature relaxation to a local energy minimum, on periodic $54\times54$ lattices and the results are averaged over independent disorder realizations and, in the clean case, over independent annealing runs, as detailed in the Supplemental Material (SM)~\cite{SM}.

{\emph{Structural and topological observables.}-- On each texture we measure three kinds of order~\cite{SM}. The topological charge is $Q=\sum_{\mathbf r}\rho(\mathbf r)$, with $\rho(\mathbf r)=(\Omega_\triangle+\Omega_\nabla)/4\pi$ the charge density of
cell $\mathbf r$ and $\Omega_{\triangle,\nabla}$ the signed solid angles
subtended by the unit spins at the vertices of its two
triangles~\cite{BergLuscher1981}; $n_{\rm sk}=81|Q|/L^2$ is the skyrmion number per
$9\times9$ cell, so that $n_{\rm sk}=1$ in the clean array. Translational order is measured by
$m_T=\sum_{\mathbf k\in S_6}|\tilde\rho(\mathbf k)|/6|\tilde\rho(0)|$, where $\tilde\rho(\mathbf k)$ is the Fourier transform of the topological-charge density $\rho(\mathbf r)$ and $S_6$ the six largest values within the first Bragg shell of a triangular lattice with the measured skyrmion density~\cite{Nishikawa2019,Su2026}. Bond-orientational order is measured by $\Phi_6=|N_b^{-1}\sum_b e^{6i\theta_b}|$, where $\theta_b$ is the angle of bond $b$ with respect to the $x$ axis and the sum runs over the $N_b$ bonds of a periodic Delaunay triangulation of the skyrmion centers~\cite{rosales2023skyrmion,Rosales2024}.


\emph{Thermal Hall response.}-- Linear spin-wave excitations about the classical magnetic structure are described in terms of the Holstein--Primakoff bosons~\cite{HolsteinPR1940}. In real space, the resulting bosonic Bogoliubov--de Gennes Hamiltonian reads $\mathcal H_m=\tfrac12\,\mathbf a^\dagger\mathbb H\,\mathbf a$, where $\mathbf a=(\{a_{\bs r}\},\{a_{\bs r}^{\dagger}\})^{T}$ is the Nambu spinor collecting the operators at all sites $\bs r$ of the lattice sample, and $\mathbb H$ is the Hamiltonian matrix~\cite{colpa1978,SM}.

In linear response, a temperature gradient drives a transverse magnon heat current $j^Q_y=\kappa_{xy}(\nabla_x T)$, with the thermal Hall conductivity given by the Kubo formula and energy-magnetization correction~\cite{Matsumoto2011b,Qin2011},
\begin{equation}
\kappa_{xy}(T)=-\frac{k_B^2T}{\hbar A}\int_0^\infty dE\,c_2[n_B(E)]\,\mathcal B_{xy}(E),
\label{eq:kappa}
\end{equation}
where $A$ is the sample area, $n_B$ the Bose--Einstein distribution, $c_2(x)=\int_0^x dt\,[\ln(1+1/t)]^2$, and $\mathcal B_{xy}(E)=\sum_{\mathbf k,n\in+}\delta(E-E_{n\mathbf k})\,\Omega^n_{xy}(\mathbf k)$ is the spectral curvature density, with $\Omega^n_{xy}$ the Berry curvature of eigen state $n$. Without translational invariance, we evaluate $\mathcal B_{xy}(E)$ in real space within the kernel polynomial method~\cite{KPM-RMP2006,Zhang2024-KPM,Lane2024,Xu2025-KPM}, expanding in Chebyshev polynomials of the rescaled dynamical matrix $\widetilde D$, with $D=\Sigma_z\mathbb H$. As detailed in the SM, this yields
\begin{equation}
\mathcal B_{xy}(a{\epsilon})=-\operatorname{Im}\sum_{\substack{m=0}}^{M-1}\sum_{\substack{n=1}}^{M-1}g_{mn}\,T_m(\epsilon)\,{\cal U}_{n}(\epsilon)\,\Theta_{mn}^{xy},
\label{eq:kpm_curvature}
\end{equation}
with $\epsilon=E/a$ the rescaled energy, $a$ the rescaling factor of $D$, $g_{mn}=(2-\delta_{m0})\,g_m g_n$ and $g_n$ the Jackson-kernel coefficients. $T_m$ and $U_m$ are the Chebyshev polynomials of the first and second kind, $\mathcal U_n(\epsilon)=\frac{4}{\pi a^3\sqrt{1-\epsilon^2}}\,U'_{n-1}(\epsilon)$~\cite{SM}, and $M$ the number of Chebyshev moments. All the dependence on the texture is in the energy-independent moments $\Theta^{xy}_{mn}={\rm Tr}[T_m(\widetilde D)V_xT_n(\widetilde D)V_y]$, with $V_{x,y}$ the velocity operators of $D$, which require only sparse matrix--vector products and stochastic traces. Eq.~\eqref{eq:kpm_curvature} holds for any stable texture within linear spin-wave theory, with no assumption of periodicity; for a periodic texture and $M\to\infty$ it reduces to the band expression of $\mathcal B_{xy}$. Alternatively, the KPM can be applied separately to the Kubo and energy-magnetization terms of $\kappa_{xy}$~\cite{Zhang2024-KPM}. In our approach, Eq.~\eqref{eq:kappa} separates the spectral curvature from the thermal weight, so the same moments give $\kappa_{xy}$ at any temperature~\cite{SM}.

%
\begin{figure}[t]
\centering
\includegraphics[width=\linewidth]{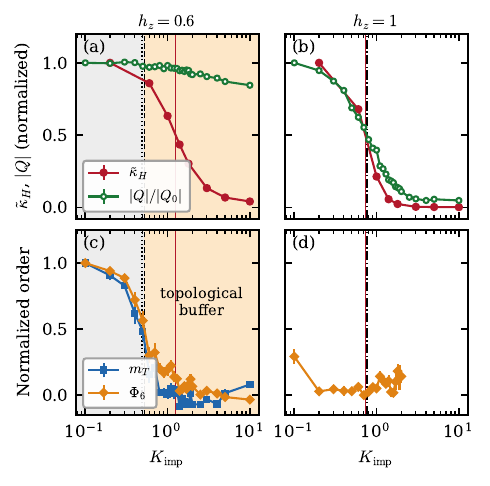}
\caption{Separation of disorder scales in a dense ($h_z=0.6$, left) and a dilute ($h_z=1$, right) skyrmion array. (a),(b) Thermal Hall response $\langle|\tilde\kappa_H|\rangle$ at $k_BT=5$, normalized to its value at $K_{\rm imp}=0.2$ (10.9 and 18.0, respectively), and topological charge $|Q|/|Q_0|$. (c) Translational order $m_T$ and bond-orientational order $\Phi_6$, normalized as $\bar X=(X-X_\infty)/(X_0-X_\infty)$, where $X_0$ is the value at the weakest disorder and $X_\infty$ the average over $K_{\rm imp}\geq3$; neither quantity vanishes in a disordered array of this size. (d) $\Phi_6$ on the scale of (c), with $X_0$ and $X_\infty$ taken at $h_z=0.6$. $m_T$ is not shown, as its finite-size floor depends on the skyrmion number; points for which fewer than two textures contain at least four skyrmion centers are omitted. Dotted, dashed and dash-dotted lines: $K^*_{m_T}$, $K^*_{\Phi_6}$ and $K^*_Q$; red lines: $K^*_\kappa$, each defined by the corresponding normalized quantity reaching $1/2$. Gray: crystalline regime; shaded: topological buffer (crystalline order lost, charge conserved), absent in the dilute array. Averages over 16 disorder realizations; error bars denote standard errors.}
\label{fig:buffer}
\end{figure}

\textit{Three disorder scales.}-- Figure~\ref{fig:buffer} illustrates the main result with two representative cases, a dense ($h_z=0.6$) and a dilute ($h_z=1$) array. With increasing pinning, structural order and the topological charge are lost at two well-separated disorder strengths. Each scale is quantified by the disorder strength $K_X^*$ at which a quantity $X$ has fallen halfway (see Fig.~\ref{fig:buffer} for the normalization). In the dense array, translational and bond-orientational order are lost together at $K^*_{\rm str}\simeq0.5$ [Fig.~\ref{fig:buffer}(c)]. Beyond this scale the skyrmion centers form a glass, and $\Phi_6$ decays towards its value for a random arrangement~\cite{SM}. The topological charge, in contrast, is nearly conserved up to the strongest disorder [Fig.~\ref{fig:buffer}(a)]. Between the two scales lies a topological buffer, in which crystalline order is lost while the charge is preserved; it extends over more than a factor of 20 in disorder strength.

The thermal Hall response sets a third scale, between the other two. We compute it from Eqs.~\eqref{eq:kappa} and~\eqref{eq:kpm_curvature} for each relaxed texture, average it over the 16 disorder realizations, and report $\tilde\kappa_H=\hbar\kappa_{xy}/(k_BJ)$; its dependence on temperature, field and disorder is detailed in the SM~\cite{SM}. At $k_BT=5$ [Fig.~\ref{fig:buffer}(a)], the response survives the structural transition almost unchanged and decays within the buffer, at $K^*_\kappa\simeq1.2$, while the charge remains nearly constant. The three scales are thus ordered as $K^*_{\rm str}<K^*_\kappa\ll K^*_Q$, with $K^*_Q>10$, and the field acts mainly on the last two. The average is representative of each sample: $\tilde\kappa_H$ has the same sign in all 16 realizations, and the spread between them is comparable to the numerical error of the KPM~\cite{SM}. The Hall response therefore survives in the skyrmion glass, yet pinning reduces it at nearly constant $Q$. This is possible because all texture dependence of Eq.~\eqref{eq:kpm_curvature} resides in the moments $\Theta^{xy}_{mn}$, which set the energy distribution of $\mathcal B_{xy}(E)$: the topological charge fixes the total emergent flux, but not how the Berry curvature is distributed among the thermally populated magnon modes.

The buffer persists throughout the dense regime, in the field range $0.3\le h_z\le0.7$~\cite{SM}. Towards the polarized state the buffer closes, as pinning removes skyrmions from an array already close to saturation, and $K^*_Q$ falls below 1 at $h_z=1$. Near the helical boundary the trend is reversed, and pinning nucleates skyrmions. The dilute array at $h_z=1$ is the opposite limit. Its skyrmions do not form a crystal even at weak disorder [Fig.~\ref{fig:buffer}(d)], and the charge decays from the onset, so there is no buffer [Fig.~\ref{fig:buffer}(b)]. The Hall response then follows the charge, with $K^*_\kappa\simeq K^*_Q\simeq0.75$, and vanishes as the last skyrmions disappear. Pinning thus acts differently in the two arrays [Fig.~\ref{fig:buffer}(a),(b)]: in the dense array it reduces $\kappa_{xy}$ at nearly constant emergent flux, whereas in the dilute array it removes the flux itself.  Conversely, at fixed pinning the field changes the number of skyrmions, and with it the emergent flux, rather than their arrangement. At $K_{\rm imp}=1.8$, where the dense array is already structurally disordered, $|\tilde\kappa_H|$ is maximal at intermediate fields and vanishes in the polarized state~\cite{SM}. Throughout the dense regime, $0.3\le h_z\le0.8$, the response per skyrmion is nearly constant, $|\tilde\kappa_H|\propto n_{\rm sk}$.

\begin{figure}[t]
\centering
\includegraphics[width=\linewidth]{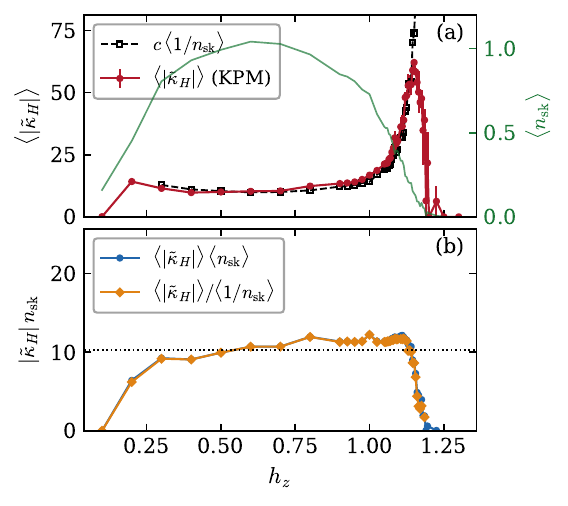}
\caption{Clean arrays ($K_{\rm imp}=0$, $54\times54$ lattice, $k_BT=5$). (a) KPM response $\langle|\tilde\kappa_H|\rangle$ (red) against the Landau-level prediction $c\langle1/n_{\rm sk}\rangle$ (open squares), with $c$ fitted on $0.3\le h_z\le0.8$; the green line is the mean skyrmion density (right axis). (b) $\langle|\tilde\kappa_H|\rangle\langle n_{\rm sk}\rangle$ and $\langle|\tilde\kappa_H|\rangle/\langle1/n_{\rm sk}\rangle$; the dotted line is $c\simeq10.2$. For the most dilute runs the prediction lies above the frame. Averages over four independent annealing runs per field, except on the coarse grid $h_z=0.1,0.2,\ldots$, where a single run was computed; the single run at $h_z=1.1$ is excluded~\cite{SM}.}
\label{fig:landau}
\end{figure}
\begin{figure}[t]
\centering
\includegraphics[width=\linewidth]{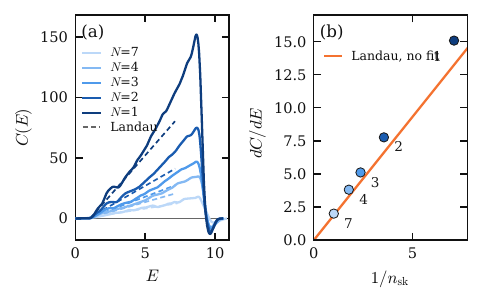}
\caption{Magnon Landau levels in the cumulative Berry curvature of the clean crystal ($24\times24$ magnetic cell, reciprocal space, $N=7$ to 1 skyrmions per cell, $n_{\rm sk}=0.98$ to 0.14). (a) $C(E)$, smoothed over $0.15J$; dashed lines are the Landau-level prediction $E/\hbar\omega_c$, with $\hbar\omega_c=2D_s\bar b$, $\bar b=4\pi n_{\rm sk}^{\rm abs}$ and $D_s=3JS/2$, with no parameter adjusted. The return to zero at the top of the band is the sum rule. (b) Slope of the rising region against $1/n_{\rm sk}$, with the same parameter-free prediction.}
\label{fig:chern}
\end{figure}

\emph{Clean limit: Landau quantization in the emergent field.}-- Without pinning the response runs the other way. Above $h_z\simeq1.04$ the polarized state is the lowest-energy configuration, but annealing still produces metastable arrays of decreasing density, which survive up to $h_z\simeq1.2$~\cite{SM}. As the field dilutes the array, $\langle|\tilde\kappa_H|\rangle$ grows from $\simeq10$ in the crystal to $\simeq50$ at $h_z\simeq1.13$, while $\langle|\tilde\kappa_H|\rangle\,n_{\rm sk}$ stays between 9 and 12 [Fig.~\ref{fig:landau}]. The enhancement near the polarized state is therefore the scaling $\tilde\kappa_H\propto1/n_{\rm sk}$. It requires neither critical fluctuations, which are absent from frozen textures and drive the large topological Hall signals of conduction electrons at a similar boundary~\cite{Raju2021}, nor a soft-mode singularity, as at field-driven transitions of collinear magnets~\cite{Neumann2022}. An independent reciprocal-space calculation in a $24\times24$ magnetic cell reproduces the scaling, with $|\tilde\kappa_H|\simeq10$ in the crystal and $|\tilde\kappa_H|\,n_{\rm sk}=9.7$--11 over a sevenfold range of density~\cite{SM}.

The scaling originates in the energy distribution of the Berry curvature. Let $C(E)$ be the curvature accumulated over all modes below $E$, normalized to one for a band of unit Chern number. When the total Chern number vanishes, integration by parts gives the exact high-temperature relation
\begin{equation}
\tilde\kappa_H^{\infty}=-\frac{1}{2\pi J}\int_0^{E_{\rm max}} C(E)\,dE.
\label{eq:main_cumul}
\end{equation}
In the clean spectra, $C(E)$ has a density-independent shape, with a slope in its rising region proportional to $1/n_{\rm sk}$ [Fig.~\ref{fig:chern}]. This accounts for the inverse-density scaling without assigning Chern numbers to individual bands, and points to Landau quantization in the emergent field. Each skyrmion carries two flux quanta, so the mean emergent field is $\bar b=4\pi n_{\rm sk}^{\rm abs}$, with $n_{\rm sk}^{\rm abs}$ the density per unit area, and the cyclotron spacing $\hbar\omega_c=2D_s\bar b$, with $D_s=3JS/2$, decreases upon dilution, so that more unit-Chern multiplets fit
within the magnon bandwidth. The measured slopes agree with the Landau-level prediction \(1/\hbar\omega_c\) within 17\%  [Fig.~\ref{fig:chern}(b)]. Approximating $C(E)$ by a triangle over the ferromagnetic bandwidth $W=9JS$ gives $-\tilde\kappa_H^\infty\simeq W^2/(4\pi J\hbar\omega_c)$; with the thermal weight at $k_BT=5$, this parameter-free estimate reproduces the computed response to
within 4\% at all five densities~\cite{SM}. The magnon Landau levels observed by neutron scattering~\cite{Weber2022} thus set the thermal Hall response quantitatively. The scaling holds for $0.3\lesssim h_z\lesssim1.13$. It fails in the helical
regime, which has no emergent field, and for $n_{\rm sk}\lesssim0.2$, where the KPM response saturates near 60 before vanishing with the last skyrmion. In the $24\times24$ cell, however, the scaling still holds at $n_{\rm sk}=0.14$ ($-\tilde\kappa_H=72$), so the Landau picture of the clean crystal remains valid there.

The clean and pinned arrays are the two ends of one picture. With the charge conserved, pinning leaves the mean emergent field and $\hbar\omega_c$ unchanged; what it adds is magnon scattering by the impurities, which broadens the Landau-like multiplets. Since the quantized response requires $\omega_c\tau\gtrsim1$, its loss would account for two observations: the response decays at a disorder scale of its own, after the crystal is gone and before the charge is, and the strongly pinned array at $K_{\rm imp}=1.8$ follows the population, with a nearly constant response per skyrmion, instead of growing as $1/n_{\rm sk}$. A static calculation does not extract $\tau$. Moreover, the full linear response of each disordered Hamiltonian also contains the distortion of the cores and the reshaping of the magnon spectrum~\cite{Mangeolle2025}. These contributions can be separated by computing the response of the disordered textures without the impurity term in the magnon Hamiltonian, and that of the clean crystal with it.

Temperature enters our calculation only through the magnon occupation; the textures are frozen. This is justified when skyrmions move slowly compared with the magnon periods, as in pinned films, where thermal displacements are slow and overdamped~\cite{Zazvorka2019}. It is not justified for weakly pinned arrays at high field and finite temperature, which are
annealed rather than quenched and can melt through a hexatic regime~\cite{Gruber2025}. The weak-disorder points are therefore the nearly clean limit of the same calculation, not a prediction for weakly pinned samples~\cite{SM}.

\emph{Conclusions.}-- The magnon thermal Hall effect of a skyrmion array needs neither a crystal nor band Chern numbers, and is not protected by topology alone. Our results separate two roles of the texture: the topological charge sets the emergent field, in which clean arrays form magnon Landau levels that account quantitatively for the response and its enhancement upon dilution; the coherence of magnon motion in that field, limited by pinning, determines how much of it reaches the heat current.

Thermal Hall transport and structural probes therefore see different things: a disordered array seen by Lorentz microscopy or small-angle scattering can still carry nearly the full response of the crystal, and the quantity to control is the pinning that limits magnon coherence, not the crystalline order. The real-space method applies unchanged to any frozen texture, from skyrmion glasses and liquids to antiferromagnetic and frustrated-magnet textures~\cite{rosales2015three,gao2020fractional,Rosales2022,mohylna2022spontaneous}, and leaves two questions open: the microscopic origin of the transport scale, and the response of arrays whose skyrmions themselves fluctuate.

\begin{acknowledgments}
R.E.T. is funded by Fondecyt Regular 1230747. H.D.R. is partially supported by CONICET (PIP 2021-112200200101480CO), SECyT UNLP PI+D X947 and X1065, and PICT-2020-SERIEA-03205.
\end{acknowledgments}

\clearpage
\onecolumngrid
\appendix
\counterwithout{equation}{section}
\setcounter{secnumdepth}{1}
\setcounter{figure}{0}
\setcounter{table}{0}
\setcounter{equation}{0}
\renewcommand{\thefigure}{S\arabic{figure}}
\renewcommand{\thetable}{S\arabic{table}}
\renewcommand{\theequation}{S\arabic{equation}}
\renewcommand{\thesection}{S\arabic{section}}

\renewcommand{\bibnumfmt}[1]{[S#1]}
\renewcommand{\citenumfont}[1]{S#1}

\begin{center}
{\large\bfseries
Supplementary Material for ``Magnon thermal Hall transport beyond the skyrmion crystal''}

\vspace{0.5em}

H. Diego Rosales$^{1,2}$
and Roberto E. Troncoso$^{3}$

\vspace{0.3em}

{\small
$^1$Instituto de F\'isica de L\'iquidos y Sistemas Biol\'ogicos (IFLYSIB), UNLP-CONICET, La Plata, Argentina and Departamento de F\'isica, Facultad de Ciencias Exactas, Universidad Nacional de La Plata, c.c. 16, suc. 4, 1900 La Plata, Argentina.\\
$^2$Departamento de Ciencias B\'asicas, Facultad de Ingenier\'ia, UNLP, 1900 La Plata, Argentina\\
$^3$Instituto de Alta Investigación, Universidad de Tarapacá,
Casilla 7D, Arica, Chile
}
\end{center}


\section{Model, units and lattice conventions}
\label{sec:sm_model}

We use the Hamiltonian of Eq.~(1) of the main text with $J=1$, $D=1$, unit-length classical spins and $S=1$ in the spin-wave expansion; all energies, fields and temperatures are quoted in units of $J$, and $k_B=1$. Sites are $\mathbf r=x\,\mathbf a_1+y\,\mathbf a_2$ with $\mathbf a_1=(1,0)$, $\mathbf a_2=(1/2,\sqrt3/2)$ and $x,y=0,\ldots,L-1$, with periodic boundary conditions. The six nearest neighbors are $\pm\mathbf a_1$, $\pm\mathbf a_2$ and $\pm(\mathbf a_2-\mathbf a_1)$. The interfacial DM vector of a bond $\mathbf r\to\mathbf r'$ is $\mathbf D_{\mathbf r\mathbf r'}=D\,\hat{\mathbf z}\times\hat{\mathbf d}_{\mathbf r\mathbf r'}$, with $\hat{\mathbf d}_{\mathbf r\mathbf r'}$ the unit bond vector. The impurity set $\Omega$ contains $583$ sites ($20\%$ of $54^2=2916$), drawn independently for each realization; in the clean case $\Omega=\emptyset$. The effective field on site $\mathbf r$ is $\mathbf H^{\rm eff}_{\mathbf r}=-\partial\mathcal H/\partial\mathbf S_{\mathbf r}$, which includes the term $2K_{\rm imp}S^z_{\mathbf r}\hat{\mathbf z}$ on impurity sites, and the energy per site is $E/N_s=\mathcal H/L^2$.

\section{Generation of the textures}
\label{sec:sm_textures}

\paragraph{Disordered textures:} For each $(h_z,K_{\rm imp})$ and each of 16 impurity realizations, a random initial configuration is annealed by Metropolis Monte Carlo with the impurity term included. The temperature is lowered geometrically, $T_j=1.2J\times0.93^{\,j}$ for $j=1,\ldots,80$ (final $T\simeq4\times10^{-3}J$), with $13N_s$ sweeps per temperature; trial moves are drawn in a cone whose opening scales with $T$, and every rejected move is replaced by an overrelaxation reflection about the local field. The final configuration is relaxed at $T=0$ with damped Landau--Lifshitz--Gilbert (LLG) dynamics, integrated site by site in random order with a fourth-order Runge--Kutta step $dt=0.01$ and Gilbert damping $\eta=0.1$, until the maximum torque $\tau_{\max}=\max_{\mathbf r}|\mathbf S_{\mathbf r}\times\mathbf H^{\rm eff}_{\mathbf r}|$ falls below $10^{-6}J$ or for at most $20N_s$ sweeps. The grid is $h_z=0.1,0.2,\ldots,1.3$ and $K_{\rm imp}=0.1,0.2,\ldots,2.0,2.5,3,4,5,10$ (2.5 and 3 are absent for $h_z\le0.5$). At $K_{\rm imp}=1.8$ the textures evolve from irregular stripes at $h_z=0.1$--0.2 to a disordered skyrmion arrangement at intermediate fields, sparse isolated skyrmions at $h_z=0.9$--1.0 and a nearly polarized state for $h_z\ge1.1$. At $h_z=0.6$, weak disorder ($K_{\rm imp}\le0.3$) preserves a nearly triangular lattice, and stronger disorder displaces the skyrmions and deforms their cores.

\paragraph{Clean $54\times54$ textures:} The clean textures used for the KPM field scan (Fig.~3 of the main text) are generated in two stages, four independent runs per field. (i) Simulated annealing: Metropolis updates in which a new spin direction is drawn in a cone around the current one, followed by $N_{\rm over}=4$ overrelaxation sweeps per Metropolis sweep, which reflect each spin about its local field and conserve the energy; the temperature is lowered geometrically from $T_0=1.2J$ by a factor 0.93 over 80 steps (final $T\simeq4\times10^{-3}J$), with $3000$ sweeps per temperature. The number of sweeps per temperature is fixed, not proportional to the number of sites. (ii) Zero-temperature relaxation by successive over-relaxation (SOR) towards the local field,
\begin{equation}
\mathbf S_{\mathbf r}\leftarrow\frac{(1-\omega)\,\mathbf S_{\mathbf r}+\omega\,\hat{\mathbf H}^{\rm eff}_{\mathbf r}}{|(1-\omega)\,\mathbf S_{\mathbf r}+\omega\,\hat{\mathbf H}^{\rm eff}_{\mathbf r}|},
\end{equation}

where $\hat{\mathbf H}^{\rm eff}_{\mathbf r}={\mathbf H^{\rm eff}_{\mathbf r}}/{|\mathbf H^{\rm eff}_{\mathbf r}|}$,  applied by the three sublattices of the triangular lattice in turn, so that each update uses the latest neighbors. We start from $\omega=1.95$ and halve $\omega-1$ whenever a sweep raises the energy. The fixed point is $\mathbf S_{\mathbf r}\parallel\mathbf H^{\rm eff}_{\mathbf r}$ at every site, that is, a stationary point of the energy; it is accepted when $\tau_{\max}<10^{-8}J$. We use SOR for the clean arrays because it converges much faster than damped LLG: on $18\times18$ test lattices it reached $\tau_{\max}<10^{-8}J$ and reproduced the energy of an independent implementation to twelve digits. The field grid is $h_z=0.05$--$1.25$ in steps of $0.025$, refined to steps of $0.005$ in $1.05\le h_z\le1.20$. The KPM scan of Fig.~3 of the main text uses four runs per field on the refined grid and a single run on the coarse grid $h_z=0.1,0.2,\ldots$

\paragraph{Metastability:} Above $h_z\simeq1.04$ the polarized state has lower energy than every texture found, so the dilute arrays produced by annealing are metastable, and different runs at the same field end with different numbers of skyrmions. Selecting the lowest-energy run would always pick the least dense one and eventually the polarized state; instead we keep every run and treat them as realizations, and the copy-to-copy spread of $n_{\rm sk}$ is what produces the large error bars of the clean response near $h_z\simeq1.1$--1.2. The frozen-texture calculation describes exactly the response of such an array.

\section{Structural and topological observables}
\label{sec:sm_order}

All observables are evaluated on the relaxed textures. Averages $\langle\cdot\rangle$ are over realizations (16 disordered, 4 clean); error bars are standard errors across them.

\paragraph{Topological charge and skyrmion density:}Each unit cell $\mathbf r$ contains an up triangle $(\mathbf r,\mathbf r+\mathbf a_1,\mathbf r+\mathbf a_2)$ and a down triangle $(\mathbf r+\mathbf a_1,\mathbf r+\mathbf a_1+\mathbf a_2,\mathbf r+\mathbf a_2)$, both counterclockwise. For a triangle $(\mathbf S_1,\mathbf S_2,\mathbf S_3)$ the signed solid angle is~\cite{SM-BergLuscher1981}

\begin{equation}
\Omega_\triangle=2\,\mathrm{atan2}\big(\mathbf S_1\cdot(\mathbf S_2\times\mathbf S_3),\;1+\mathbf S_1\cdot\mathbf S_2+\mathbf S_2\cdot\mathbf S_3+\mathbf S_3\cdot\mathbf S_1\big),
\end{equation}

with the two-argument arctangent ${\rm atan2}(y,x)\in(-\pi,\pi]$, so that $|\Omega_\triangle|<2\pi$. The topological-charge density on cell $\mathbf r$ is $\rho(\mathbf r)=(\Omega_{\triangle}+\Omega_{\nabla})/4\pi$, and $Q=\sum_{\mathbf r}\rho(\mathbf r)$ is an integer for any configuration in which no triangle is degenerate. Skyrmions in the field direction of our convention carry $Q=-1$ each. We report the density per $9\times9$ reference cell, $n_{\rm sk}=81|Q|/L^2$, so that the clean SkX has $n_{\rm sk}=1$, and $|Q|/|Q_0|=\langle n_{\rm sk}\rangle/\langle n_{\rm sk}\rangle_{K_{\rm imp}=0.1J}$. We distinguish $n_{\rm sk}$ from the density of detected centers, $n_c=81N_c/L^2$: the two coincide only for well-separated skyrmions of unit charge and one polarity, and their agreement in Fig.~\ref{fig:sm_main}(c),(f) is an independent check of the center detection.

\paragraph{Skyrmion centers:} Two center-finding procedures are used, both checked against $Q$. For the local indicators $V_6$, $O_6$ and $f_{\rm def}$ (Fig.~\ref{fig:sm_main}), centers are the maxima of $1-S^z_{\mathbf r}$ smoothed with a periodic Gaussian of width 1.2 lattice spacings in the triangular metric, restricted to sites with $S^z_{\mathbf r}\le0$, to peaks above 20\% of the maximum, and to a minimum separation of 3.5 lattice spacings. Each candidate is assigned the solid angles of its periodic Voronoi cell, and candidates carrying $|Q_c|<1/2$ are discarded iteratively; the number of centers is not forced to equal $|Q|$. The Delaunay triangulation uses Cartesian positions with periodic images. Textures with fewer than four centers, where the indicators are undefined, are excluded; this happens only near the polarized state. For $\Phi_6$ (main text), centers are the clusters of sites with $S^z_{\mathbf r}<0$ connected through nearest-neighbor bonds on the torus, keeping clusters of two or more sites; the center of a cluster $\mathcal C$ is the weighted circular mean of each oblique coordinate,

\begin{equation}
\bar x=\frac{L}{2\pi}\arg\sum_{\mathbf r\in\mathcal C}w_{\mathbf r}\,e^{2\pi ix_{\mathbf r}/L},
\end{equation}

and $w_{\mathbf r}=-S^z_{\mathbf r},$ and likewise for $\bar y$, which is insensitive to clusters that wrap around the periodic boundary.

\paragraph{Bond-orientational order:} Center positions are converted to Cartesian coordinates, $\mathbf R_i=\bar x_i\mathbf a_1+\bar y_i\mathbf a_2$, since distances and angles in the oblique basis are not the physical ones. The centers are triangulated with a Delaunay triangulation of the central copy plus its eight periodic images $\mathbf R_i+L(n_1\mathbf a_1+n_2\mathbf a_2)$, $n_{1,2}\in\{-1,0,1\}$; bonds with at least one end in the central copy are kept, each image is mapped back to its original center, and periodic duplicates (same pair, same displacement) are removed. With $\theta_b$ the angle of bond $b$ and $\theta_{ij}$ that of the bond between centers $i$ and $j$,
\begin{eqnarray}
&\Phi_6=\Big|\frac{1}{N_b}\sum_b e^{6i\theta_b}\Big|,\qquad
\psi_6(i)=\frac{1}{z_i}\sum_{j\in\mathcal N_i}e^{6i\theta_{ij}},\qquad
V_6=\Big[\frac{1}{N_{\rm sk}}\sum_i|\psi_6(i)|^2\Big]^{1/2}&,\nonumber\\
&O_6=\Big|\frac{1}{N_{\rm sk}}\sum_i\psi_6(i)\Big|,\qquad
f_{\rm def}=\frac{1}{N_{\rm sk}}\sum_i\mathbf{1}_{z_i\neq6}&,
\end{eqnarray}
where $\mathcal N_i$ are the Delaunay neighbors of $i$ and $z_i=|\mathcal N_i|$. $\Phi_6$ and $O_6$ both measure global orientational coherence ($\Phi_6$ weighs bonds, $O_6$ centers), $V_6$ the local sixfold order irrespective of orientation, and $f_{\rm def}$ the fraction of centers with coordination other than six. For a random arrangement of $N_b$ bonds $\Phi_6\sim N_b^{-1/2}\approx0.1$ at our sizes. Note that $f_{\rm def}$ counts coordination defects of the network of skyrmion centers, not defects of the microscopic spin texture.

\paragraph{Translational order:} We use a first-shell translational-order indicator. From the Fourier transform of the charge density,
\begin{equation}
\tilde\rho(\mathbf k)=\sum_{\mathbf r}\rho(\mathbf r)\,e^{-i\mathbf k\cdot\mathbf r},
\end{equation}
where $\mathbf k=\frac{m\,\mathbf b_1+n\,\mathbf b_2}{L},$ and $m,n=0,\ldots,L-1,$  with $\mathbf b_i\cdot\mathbf a_j=2\pi\delta_{ij}$, we define
\begin{equation}
m_T=\frac{1}{6}\sum_{\mathbf k\in\mathcal S_6}\frac{|\tilde\rho(\mathbf k)|}{|\tilde\rho(\mathbf 0)|},
\end{equation}
where $\mathcal S_6$ are the six largest values of $|\tilde\rho(\mathbf k)|$ within the first Bragg shell $0.6G_0<|\mathbf k|<1.4G_0$. Here $G_0=4\pi/(\sqrt3a_{\rm sk})$ is the first reciprocal vector of a triangular lattice with the measured density, $a_{\rm sk}=[2/(\sqrt3\,n_A)]^{1/2}$ and $n_A=|Q|/A$. For a crystal the six values are the Bragg peaks, and $m_T$ is the form factor of a single skyrmion at $G_0$ ($m_T=0.32$ at $h_z=0.6$); for a disordered array the six largest values on the diffuse ring are of order $N_{\rm sk}^{-1/2}$, which gives the finite-size floor $m_T\simeq0.17$ for 36 skyrmions. The choice of the largest six makes $m_T$ independent of the orientation of the array, so that it does not drop merely because the lattice rotates. This is the construction of Refs.~\cite{SM-Nishikawa2019,SM-Su2026} applied to the topological-charge density instead of the skyrmion centers, with the FFT convention of numpy (no normalization, indices folded to $m,n\in[-L/2,L/2)$ before computing $|\mathbf k|$). Two caveats apply. The six largest values are not required to form a hexagon, so $m_T$ measures the concentration of weight in the first shell rather than identifying triangular order. And since $\tilde\rho(\mathbf k)$ contains the form factor of each skyrmion, $m_T$ also responds to the deformation of the cores. That this is not what drives its decay follows from $\Phi_6$, which depends only on the center positions and falls at the same disorder strength (Table~\ref{tab:fields}).

Neither $m_T$ nor $\Phi_6$ vanishes for a disordered array of 36 skyrmions. To compare their decay with that of the charge, we use
\begin{equation}
\bar X(K_{\rm imp})=\frac{\langle X\rangle(K_{\rm imp})-X_\infty}{\langle X\rangle(K_{\rm min})-X_\infty},
\end{equation}

where $X_\infty=\overline{\langle X\rangle}\big|_{K_{\rm imp}\ge3J},$ and $K_{\rm min}=0.1J,$ so that $\bar X=1$ at the weakest disorder and $\bar X\simeq0$ at the disordered floor; for the charge we use $|Q|/|Q_0|$ directly. $X_\infty$ is an empirical plateau of the strongly pinned textures, not a computed random reference: repulsion between pinned skyrmions can keep short-range positional correlations, and the plateau of $m_T$ (0.17--0.19) is indeed flat while $\Phi_6$ keeps decreasing (Table~\ref{tab:order}). The half-drop scale $K^*_X$ is the first crossing of $\bar X=1/2$, interpolated linearly in $\ln K_{\rm imp}$ between grid points, and quoted to the resolution of the grid, $\pm0.1J$ in the relevant range; for the Hall response we use $\langle|\tilde\kappa_H|\rangle/\langle|\tilde\kappa_H|\rangle_{\min}$, where the minimum disorder computed is $K_{\rm imp}=0.2$. Ref.~\cite{SM-Su2026} locates its scales at the maxima of the susceptibilities $\chi_X=L^2(\langle X^2\rangle-\langle X\rangle^2)$; with 16 realizations per point these maxima are broad and noisy in our data (for instance $\chi_{\Phi_6}$ has a plateau over $0.4\le K_{\rm imp}\le0.7$ at $h_z=0.6$), while the half-drop points are stable, and both criteria place the structural collapse in the same interval.

Table~\ref{tab:order} lists the observables at $h_z=0.6$.

\begin{table}[h]
\caption{Disorder dependence at $h_z=0.6$ (16 realizations; $54\times54$). $\langle|\tilde\kappa_H|\rangle$ at $k_BT=5$.}
\begin{ruledtabular}
\begin{tabular}{ccccccc}
$K_{\rm imp}$ & $n_{\rm sk}$ & $|Q|/|Q_0|$ & $m_T$ & $\Phi_6$ & $f_{\rm def}$ & $\langle|\tilde\kappa_H|\rangle$ \\
\hline
0.1 & 1.019 & 1.000 & 0.318 & 0.988 & 0.00 & -- \\
0.2 & 1.016 & 0.997 & 0.305 & 0.936 & 0.01 & 10.87 \\
0.4 & 1.021 & 1.002 & 0.265 & 0.747 & 0.08 & -- \\
0.5 & 0.995 & 0.976 & 0.245 & 0.611 & 0.15 & -- \\
0.6 & 0.988 & 0.969 & 0.200 & 0.383 & 0.27 & 9.3 \\
1.0 & 1.000 & 0.981 & 0.178 & 0.289 & 0.34 & 6.87 \\
1.8 & 0.965 & 0.947 & 0.169 & 0.190 & 0.41 & 3.28 \\
2.0 & 0.936 & 0.918 & 0.167 & 0.180 & 0.45 & -- \\
3.0 & 0.922 & 0.905 & 0.173 & 0.151 & 0.49 & 1.45 \\
5.0 & 0.887 & 0.871 & 0.179 & 0.110 & 0.49 & 0.75 \\
10 & 0.861 & 0.845 & 0.189 & 0.092 & 0.58 & 0.44 \\
\end{tabular}
\end{ruledtabular}
\label{tab:order}
\end{table}
%

\section{Disorder scales at all fields}
\label{sec:sm_fields}

The analysis of Fig.~2 of the main text was repeated at every field of the grid (Fig.~\ref{fig:sm_fields}, Table~\ref{tab:fields}). For $h_z\le0.2$ and $h_z\ge1.1$ the weakest-disorder texture contains fewer than about four skyrmions in the $54\times54$ lattice (or is helical), and normalizing by it is meaningless; these fields appear only in the table. At $h_z=0.3$ and $0.8$--$1.0$ the translational order of the weakest-disorder texture is already close to its finite-size floor, which itself depends on the number of skyrmions, so $\bar m_T$ is not meaningful there and is omitted; $\Phi_6$ and $|Q|$ are unaffected.

\begin{table}[h]
\caption{Skyrmion density at the weakest and strongest disorder, and half-drop scales, at each field. A dash means that the quantity does not fall to one half within $K_{\rm imp}\le10$, or is not defined (see text).}
\begin{ruledtabular}
\begin{tabular}{cccccc}
$h_z$ & $n_{\rm sk}(K_{\rm imp}=0.1J)$ & $n_{\rm sk}(K_{\rm imp}=10J)$ & $K^*_{m_T}$ & $K^*_{\Phi_6}$ & $K^*_Q$ \\
\hline
0.1 & 0.005 & 0.33 & -- & -- & -- \\
0.2 & 0.085 & 0.63 & -- & -- & -- \\
0.3 & 0.86 & 0.80 & -- & 0.42 & -- \\
0.4 & 1.02 & 0.91 & 0.49 & 0.62 & -- \\
0.5 & 1.02 & 0.93 & 0.55 & 0.67 & -- \\
0.6 & 1.02 & 0.86 & 0.49 & 0.52 & -- \\
0.7 & 1.01 & 0.67 & 0.27 & 0.40 & -- \\
0.8 & 0.93 & 0.42 & -- & 0.31 & 7.5 \\
0.9 & 0.84 & 0.17 & -- & 0.23 & 2.2 \\
1.0 & 0.62 & 0.03 & -- & 0.12 & 0.76 \\
1.1 & 0.12 & 0.005 & -- & -- & -- \\
1.2, 1.3 & 0 & 0 & -- & -- & -- \\
\end{tabular}
\end{ruledtabular}
\label{tab:fields}
\end{table}
\begin{figure}[t]
\centering
\includegraphics[width=\linewidth]{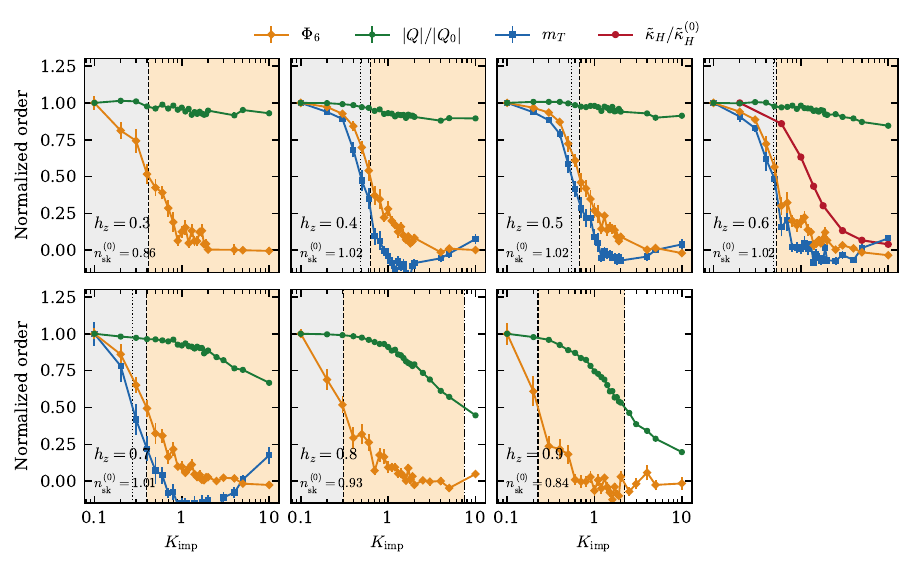}
\caption{Normalized translational order $\bar m_T$, bond-orientational order $\bar\Phi_6$ and topological charge $|Q|/|Q_0|$ against $K_{\rm imp}$ at each field, as in Fig.~2 of the main text; at $h_z=0.6$ the normalized Hall response is added. Dotted, dashed and dash-dotted lines mark $K^*_{m_T}$, $K^*_{\Phi_6}$ and $K^*_Q$. Gray: crystalline regime; shaded: topological buffer. $n_{\rm sk}^{(0)}$ is the density at $K_{\rm imp}=0.1$. $\bar m_T$ is omitted where it is not defined (see text); $h_z=1.0$, where fewer than two skyrmions survive at strong disorder, appears in Table~\ref{tab:fields} and in Fig.~2(b),(d) of the main text.}
\label{fig:sm_fields}
\end{figure}
%

\section{Spin waves}
\label{sec:sm_spinwaves}

Around the classical texture we introduce local frames $\{\hat{\mathbf e}_{\mathbf r}^{1},\hat{\mathbf e}_{\mathbf r}^{2},\hat{\mathbf e}_{\mathbf r}^{3}\}$ with $\langle\mathbf S_{\mathbf r}\rangle=S\hat{\mathbf e}_{\mathbf r}^{3}$, and Holstein--Primakoff bosons~\cite{SM-HolsteinPR1940}, $S_{\mathbf r}^{+}=(2S-a_{\mathbf r}^{\dagger}a_{\mathbf r})^{1/2}a_{\mathbf r}$, $S_{\mathbf r}^{3}=S-a_{\mathbf r}^{\dagger}a_{\mathbf r}$. To quadratic order,

\begin{equation}
\mathcal H_m=\frac{1}{2}\mathbf a^{\dagger}\mathbb H\mathbf a,\qquad
\mathbb H=\begin{pmatrix}\mathbb H^{11} & \mathbb H^{12}\\ \mathbb H^{21} & \mathbb H^{22}\end{pmatrix},
\end{equation}

with $\mathbb H^{21}=(\mathbb H^{12})^{\dagger}$ and $\mathbf a=(a_1,\ldots,a_N,a_1^{\dagger},\ldots,a_N^{\dagger})^{T}$. The linear terms vanish because the texture is a stationary point of the energy, which is why the relaxation of Sec.~\ref{sec:sm_textures} must reach small torques. The noncollinear texture generates anomalous terms $a_{\mathbf r}a_{\mathbf r'}$, giving a bosonic Bogoliubov--de Gennes structure. Excitation energies and modes follow from $D|u_\nu\rangle=E_\nu|u_\nu\rangle$ with $D=\Sigma_z\mathbb H$ and $\langle\widetilde u_\lambda|u_\mu\rangle=\delta_{\lambda\mu}$~\cite{SM-colpa1978}. Traces run over all site and Nambu indices without normalization.

\section{Thermal Hall conductivity}
\label{sec:sm_kappa}

For a periodic texture, the thermal Hall conductivity, including the energy-magnetization correction, is~\cite{SM-Matsumoto2011b,SM-Zhang2024}
\begin{equation}
\kappa_{xy}(T)=-\frac{k_B^2T}{\hbar}\sum_{n\in+}\int_{\rm BZ}\frac{d^2k}{(2\pi)^2}\,c_2[n_B(E_{n\mathbf k})]\,\Omega^n_{xy}(\mathbf k),
\label{eq:sm_kubo}
\end{equation}

with the Berry curvature

\begin{equation}
\Omega^n_{xy}(\mathbf k)=-2\,\mathrm{Im}\sum_{m\ne n}
\frac{\langle\widetilde u_{n\mathbf k}|V_x|u_{m\mathbf k}\rangle\langle\widetilde u_{m\mathbf k}|V_y|u_{n\mathbf k}\rangle}{(E_{n\mathbf k}-E_{m\mathbf k})^2},
\end{equation}

where $V_\alpha=\partial_{k_\alpha}D(\mathbf k)$ is the velocity operator and $\langle\widetilde u_{n\mathbf k}|$ is the left eigenvector of $D(\mathbf k)$ dual to $|u_{n\mathbf k}\rangle$. The thermal sum runs over the physical positive-energy modes, $n\in+$, while the sum over $m$ includes their negative-energy partners and uses the paraunitary metric~\cite{SM-MookPRB2019}. Since the weight $c_2$ depends on $E_{n\mathbf k}$, $\kappa_{xy}$ can be finite even when all Chern numbers vanish~\cite{SM-Zhang2024}. Defining $\mathcal B_{xy}(E)=\sum_{\mathbf k,n\in+}\delta(E-E_{n\mathbf k})\Omega^n_{xy}(\mathbf k)$, with $\sum_{\mathbf k}=A\int_{\rm BZ}d^2k/(2\pi)^2$, and inserting $c_2[n_B(E_{n\mathbf k})]=\int_0^\infty dE\,c_2[n_B(E)]\delta(E-E_{n\mathbf k})$ gives Eq.~(2) of the main text.

With the spectral projectors $P_\lambda=|u_\lambda\rangle\langle\widetilde u_\lambda|$, $\delta(E-D)=\sum_\lambda\delta(E-E_\lambda)P_\lambda$, and $\mathcal P(E)=(G^R+G^A)/2$, $G^{R/A}={[(E\pm i0^+)-D]^{-1}}$, the spectral curvature takes the trace form
\begin{equation}
\mathcal B_{xy}(E)=2\,\mathrm{Im}\,\mathrm{Tr}\!\left[\delta(E-D)\,V_x\,\mathcal P'(E)\,V_y\right],
\label{eq:sm_trace}
\end{equation}
where $\mathcal P'={d\mathcal P}/{dE}$. {The $m=n$ term is real and does not contribute. For a periodic texture, Eq.~\eqref{eq:sm_trace} reduces to the band definition above; for a general texture it defines $\mathcal B_{xy}$ without Bloch momentum, and it is evaluated by the KPM in Sec.~\ref{sec:sm_kpm}, which gives Eq.~(3) of the main text.}

We write $\mathcal B_H=(\mathcal B_{xy}-\mathcal B_{yx})/2$ and $\kappa_H=(\kappa_{xy}-\kappa_{yx})/2$. Both equal the $xy$ components because $\Omega^n_{yx}=-\Omega^n_{xy}$, and the KPM uses the antisymmetric forms to cancel stochastic noise (Sec.~\ref{sec:sm_kpm}). When $\int_0^\infty dE\,\mathcal B_H(E)=0$, equivalently $\sum_{n\in+}\int_{\rm BZ}d^2k\,\Omega^n_{xy}=0$ for a periodic texture, the high-temperature limit of $\kappa_H$ is the first moment, $(k_B/\hbar A)\int dE\,E\,\mathcal B_H(E)$. For $k_BT$ much larger than the {largest magnon energy}, $c_2\simeq\pi^2/3-E/k_BT$, so $\kappa_H$ saturates at high temperature. We verify the momentum-space sum rule for the clean textures by diagonalization (Sec.~\ref{sec:sm_fourier}).

\section{Kernel polynomial method}
\label{sec:sm_kpm}

The eigenvalues of the bosonic dynamical matrix $D=\Sigma_z H$ come in pairs $\pm E$, so we take symmetric spectral bounds $\pm E_{\max}$, with $E_{\max}$ above the largest magnon energy by a small margin. We rescale $\widetilde D=D/a$ with $a=E_{\max}$, so that its eigenvalues lie in $(-1,1)$, and define $\epsilon=E/a$. The construction assumes that $D$ is diagonalizable with a real spectrum, as for a stable texture. The Chebyshev vectors $|t_m\rangle=T_m(\widetilde D)|v\rangle$ follow from $|t_0\rangle=|v\rangle$, $|t_1\rangle=\widetilde D|v\rangle$ and $|t_{m+1}\rangle=2\widetilde D|t_m\rangle-|t_{m-1}\rangle$. The damped expansions of the spectral function and of the principal part of the resolvent, $\mathcal P_M(E)\simeq{\rm P}\,(E-D)^{-1}$, are
\begin{align}
\delta_M(E-D)&=\frac{1}{\pi a\sqrt{1-\epsilon^2}}\sum_{m=0}^{M-1}h_m g_m T_m(\epsilon)T_m(\widetilde D),\\
\mathcal P_M(E)&=-\frac{2}{a}\sum_{n=1}^{M-1}g_n U_{n-1}(\epsilon)T_n(\widetilde D),
\end{align}
with $h_m=2-\delta_{m0}$, $U_{n-1}(\epsilon)=\sin(n\arccos\epsilon)/\sqrt{1-\epsilon^2}$ and the Jackson coefficients
\begin{equation}
g_m=\frac{(M-m+1)\cos(m\varphi_M)+\sin(m\varphi_M)\cot\varphi_M}{M+1},
\end{equation}
and $\varphi_M=\frac{\pi}{M+1}.$ Combining them, the spectral curvature density is
\begin{equation}
\mathcal B_{\alpha\beta}(E)=-\frac{4}{\pi a^3\sqrt{1-\epsilon^2}}\,\operatorname{Im}\sum_{m=0}^{M-1}\sum_{n=1}^{M-1}h_m g_m g_n\,T_m(\epsilon)\,U_{n-1}'(\epsilon)\,\Theta_{mn}^{\alpha\beta},
\end{equation}
with $\Theta_{mn}^{\alpha\beta}={\rm Tr}[T_m(\widetilde D)V_\alpha T_n(\widetilde D)V_\beta]$ estimated with $R$ random vectors. The index $m$ comes from the spectral delta function and $n$ from the differentiated resolvent, with
\begin{equation}
U_{n-1}'(\epsilon)=\frac{\epsilon\sin(n\theta)-n\sqrt{1-\epsilon^2}\cos(n\theta)}{(1-\epsilon^2)^{3/2}},\qquad \theta=\arccos\epsilon,
\end{equation}
so that the $n=1$ term vanishes. The thermal Hall conductivity, $\kappa_H\equiv\kappa_{xy}$, is computed with the antisymmetric part $\mathcal B_H=(\mathcal B_{xy}-\mathcal B_{yx})/2$ and runs over the positive-energy half of the spectrum:
\begin{equation}
\kappa_H(T)=-\frac{k_B^2Ta}{\hbar A}\int_{0}^{\bar\epsilon}d\epsilon\,c_2[n_B(a\epsilon)]\,\mathcal B_H(a\epsilon),
\end{equation}
where the factor $a$ is the Jacobian of $E=a\epsilon$. The cutoff $\bar\epsilon<1$ lies above the positive spectral edge, so that the weight spread beyond the edge by the Jackson kernel, whose resolution is of order $\pi a/M$, is retained. The production runs use $M=1536$, $R=16$, $N_E=4096$ energy points and $\bar\epsilon=0.995$, for both the disordered and the clean $54\times54$ textures.

The thermal weight varies on the scale $k_BT$. At $k_BT=5$ this is much larger than the kernel resolution $\pi a/M$, even for the widest spectra, so $\kappa_H$ is insensitive to the Jackson broadening. Resolution matters only where the response depends on spectral structure finer than $\pi a/M$. The relevant case is the dilute clean array, where the cyclotron energy of the uniform-field model, $\hbar\omega_c\simeq0.54J\,n_{\rm sk}$ (with $n_{\rm sk}$ normalized to the clean crystal), is about $0.11J$ at $n_{\rm sk}=0.2$, against $\pi a/M\simeq0.02J\,(a/10J)$.


The KPM output contains $\tilde\kappa_{xy}$ and $\tilde\kappa_{yx}$ separately, and we report their antisymmetric part, $\tilde\kappa_H=(\tilde\kappa_{xy}-\tilde\kappa_{yx})/2$. For the disorder scan at $h_z=0.6$, the stochastic error of the symmetric part, $(\tilde\kappa_{xy}+\tilde\kappa_{yx})/2$, is 3--34, against 0.03--0.09 for $\tilde\kappa_H$ (both in the units of $\tilde\kappa_H$). The stochastic noise of the two components is almost fully correlated and cancels in the antisymmetric part, and the mean symmetric residual is compatible with zero for all $K_{\rm imp}$. In this scan, $\tilde\kappa_H$ has the same sign in all 16 realizations at every $K_{\rm imp}$ [Fig.~\ref{fig:sm_stats}(a)]. The standard deviation of $\tilde\kappa_H$ across realizations is 1.3--2.5 times the mean stochastic error of a single realization [Fig.~\ref{fig:sm_stats}(c)]; since this error is 0.03--0.09, differences between two textures below $\sim0.1$ are not resolved. Error bars are standard errors across the 16 realizations. At $h_z=0.1$, $K_{\rm imp}=1.8$ and $k_BT=5$, two realizations give $\tilde\kappa_H\simeq-0.22$ and the other fourteen between $-0.6$ and $-1.1$ [Fig.~\ref{fig:sm_stats}(b)].

\begin{figure}[t]
\centering
\includegraphics[width=\linewidth]{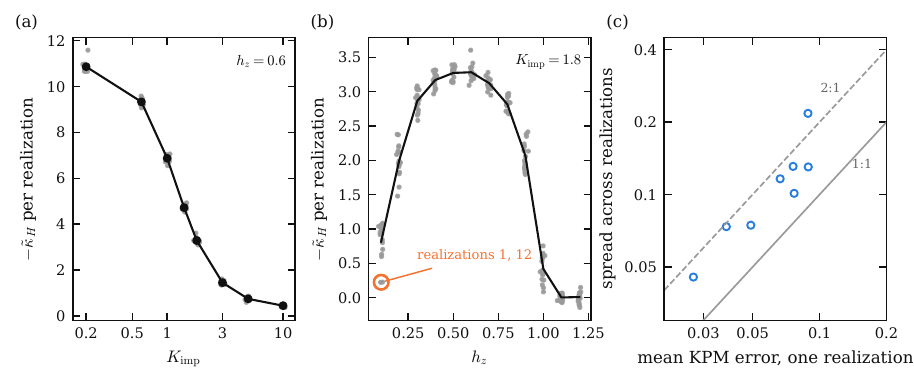}
\caption{Per-realization KPM results at $k_BT=5$. (a) $-\tilde\kappa_H$ for each of the 16 realizations (gray dots, jittered horizontally) and their average with standard errors (black) versus $K_{\rm imp}$ at $h_z=0.6$. (b) The same versus $h_z$ at $K_{\rm imp}=1.8$; the orange circle marks the two outlying realizations at $h_z=0.1$. (c) Spread across realizations against the mean stochastic error of a single realization, for the $K_{\rm imp}$ scan; the solid and dashed lines mark ratios 1:1 and 2:1.}
\label{fig:sm_stats}
\end{figure}
%

\section{Field and disorder scans: structure and response}
\label{sec:sm_routes}

Figure~\ref{fig:sm_main} collects the disorder scan at $h_z=0.6$ and the field scan at $K_{\rm imp}=1.8$ with the local indicators $V_6$, $O_6$ and $f_{\rm def}$. At $h_z=0.6$, $V_6$ falls from nearly 1 to 0.5--0.6 for $K_{\rm imp}\gtrsim1$, while $O_6$ drops further and $f_{\rm def}$ grows; the skyrmion density stays close to one per cell up to $K_{\rm imp}=2$ and is still $0.86$--$0.9$ at $K_{\rm imp}=10$. At $K_{\rm imp}=1.8$ the field instead changes the population: $n_{\rm sk}$ has a broad maximum at intermediate field and vanishes on approaching the polarized state, while the orientational indicators change much less. Between $K_{\rm imp}=1$ and 1.8 at $h_z=0.6$ the response is halved ($6.87\to3.28$), while $V_6$ and $n_{\rm sk}$ change by less than 10\% and $O_6$ only drifts from about 0.3 to 0.2: the decay of the response is not driven by the structural indicators.

\begin{figure*}[t]
\centering
\includegraphics[width=0.98\textwidth]{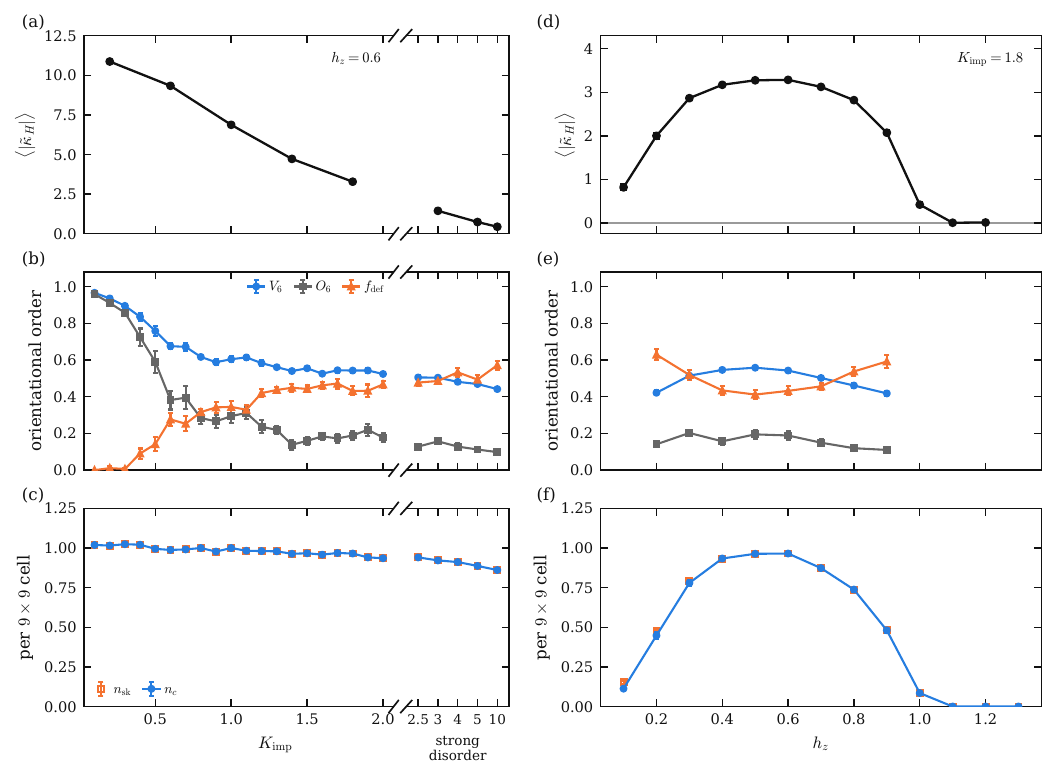}
\caption{Thermal Hall response and local structure of the disordered textures. Left column: $h_z=0.6$ versus $K_{\rm imp}$; the axis break separates $K_{\rm imp}\le2$ from the strongly disordered cases. Right column: $K_{\rm imp}=1.8$ versus $h_z$. (a),(d) $\langle|\tilde\kappa_H|\rangle$ at $k_BT=5$; the sign is the same in every realization at all points shown, except for $h_z\ge1.1$, where the response is compatible with zero. (b),(e) $V_6$ (circles), $O_6$ (squares) and $f_{\rm def}$ (triangles). (c),(f) density of detected centers $n_c=81N_c/L^2$ (filled circles) and $n_{\rm sk}=81|Q|/L^2$ (open squares), per $9\times9$ cell. Averages over 16 realizations, standard errors across them.}
\label{fig:sm_main}
\end{figure*}

\section{Temperature dependence}
\label{sec:sm_temperature}

The response grows with temperature and saturates for $k_BT\gtrsim5$--10 [Fig.~\ref{fig:sm_temperature}(a)], as expected from the high-temperature form of $c_2$ (Sec.~\ref{sec:sm_kappa}). These temperatures describe the harmonic magnon model rather than the spin system, which is not controlled that far above the magnetic energy scale; we use $k_BT=5$ as the saturated value of the texture property. At $h_z=0.6$ and $K_{\rm imp}=1.8$ the response is 0.10, 0.69 and 3.28 at $k_BT=0.5$, 1 and 5. The field dependence at $k_BT=1$ is close to that at 5, whereas at $k_BT=0.5$ the maximum moves to lower field [Fig.~\ref{fig:sm_temperature}(b),(c)], as expected if the low-energy magnons that dominate at low temperature have a different field dependence from the spectrum as a whole.

\begin{figure}[t]
\centering
\includegraphics[width=\linewidth]{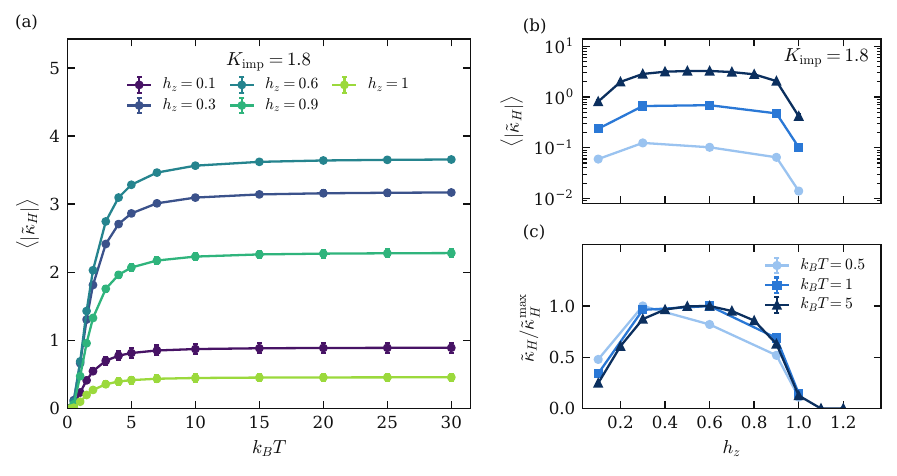}
\caption{Temperature and field dependence of the disorder-averaged response at $K_{\rm imp}=1.8$. (a) $\langle|\tilde\kappa_H|\rangle$ against $k_BT$ for the indicated fields. (b) $\langle|\tilde\kappa_H|\rangle$ against $h_z$ at $k_BT=0.5$, 1 and 5, on a logarithmic scale, for $h_z\le1$; the two lower temperatures are sampled at five fields. (c) The same curves normalized to their own maximum. Symbols average $|\tilde\kappa_H|$ over the 16 disorder realizations; error bars are one standard error.}
\label{fig:sm_temperature}
\end{figure}
%

\section{Clean arrays: Landau scaling of the KPM response}
\label{sec:sm_landau_kpm}

For the clean $54\times54$ textures, the KPM response is computed for each annealing run and averaged per field; the skyrmion density of each run is measured as in Sec.~\ref{sec:sm_order}. If $\tilde\kappa_H=c/n_{\rm sk}$ holds run by run, then the averages satisfy
\begin{equation}
\langle|\tilde\kappa_H|\rangle=c\,\Big\langle\frac{1}{n_{\rm sk}}\Big\rangle,
\label{eq:sm_landau_avg}
\end{equation}
which is not the same as $c/\langle n_{\rm sk}\rangle$ when the runs at one field differ in density, as they do in the metastable regime. Figure~3(b) of the main text shows both $\langle|\tilde\kappa_H|\rangle\langle n_{\rm sk}\rangle$ and $\langle|\tilde\kappa_H|\rangle/\langle1/n_{\rm sk}\rangle$; they coincide wherever the runs agree, and the second is the correct test of Eq.~\eqref{eq:sm_landau_avg}. The constant $c=10.2$ is the mean of $\langle|\tilde\kappa_H|\rangle\langle n_{\rm sk}\rangle$ over $0.3\le h_z\le0.8$. Over $0.3\lesssim h_z\lesssim1.13$ the ratio stays within $c\pm15\%$ while $\langle|\tilde\kappa_H|\rangle$ grows from $\simeq10$ to $\simeq50$. The single run computed at $h_z=1.1$ gives $|\tilde\kappa_H|=60.6$, against 31 and 36 at $h_z=1.095$ and 1.105, nearly twice its neighbors, and is excluded as an outlier. Fields at which at least one run ends in the polarized state ($n_{\rm sk}=0$) are omitted from the ratio, since $1/n_{\rm sk}$ is undefined there; near the upper end of the dilute regime the average therefore combines the enhancement within runs that keep skyrmions with the decreasing fraction of such runs. Below $h_z\simeq0.3$ the clean state is helical or mixed and the relation does not apply. For $n_{\rm sk}\lesssim0.2$ the response saturates below the prediction; the reciprocal-space calculation still follows it at $n_{\rm sk}=0.14$ (Sec.~\ref{sec:sm_fourier}).

\section{Clean skyrmion crystal in reciprocal space}
\label{sec:sm_fourier}

Following Refs.~\cite{SM-diazPRL2019,SM-diazPRB2020}, we write $i=(\mathbf R,\mu)$ with $\mu=1,\ldots,N_s$ inside the magnetic cell and $a_{\mathbf R\mu}=N_c^{-1/2}\sum_{\mathbf k}e^{i\mathbf k\cdot(\mathbf R+\mathbf r_\mu)}a_{\mathbf k\mu}$, so that $\mathcal H^{(2)}=\frac12\sum_{\mathbf k}\Psi_{\mathbf k}^{\dagger}M(\mathbf k)\Psi_{\mathbf k}$ with $\Psi_{\mathbf k}=(a_{\mathbf k1},\ldots,a_{\mathbf kN_s},a^\dagger_{-\mathbf k1},\ldots,a^\dagger_{-\mathbf kN_s})^T$ and
\begin{equation}
M(\mathbf k)=\begin{pmatrix}A(\mathbf k) & B(\mathbf k)\\ B^\dagger(\mathbf k) & A^T(-\mathbf k)\end{pmatrix},
\end{equation}

and $D(\mathbf k)=\Sigma_z M(\mathbf k)$. For a stable texture the regularized $M(\mathbf k)$ is positive definite and is diagonalized with the Colpa construction~\cite{SM-colpa1978}; left eigenvectors are $\langle\widetilde u_{n\mathbf k}|=s_n\langle u_{n\mathbf k}|\Sigma_z$ with Krein signature $s_n=\pm1$, and the physical bands are the $N_s$ positive-energy, positive-signature states. The Berry curvature follows from Eq.~\eqref{eq:sm_kubo}, and Chern numbers of isolated bands, $C_n=(2\pi)^{-1}\int_{\rm BZ}d^2k\,\Omega^n_{xy}$, are cross-checked with the Fukui--Hatsugai--Suzuki link method. Since $\int_{\rm BZ}d^2k\,\Omega^n_{xy}$ does not depend on the size of the magnetic cell, $\kappa_{xy}$ is a sum over the bands of that cell and not an average over them; we quote it as $\tilde\kappa_H=\hbar\kappa_{xy}/(k_BJ)$, the normalization used for the real-space data with $E_0=J$.

The textures are generated at each field in a $24\times24$ rhombic cell: simulated annealing over 80 temperatures with overrelaxation, then damped LLG in blocks until the energy change per site is below $10^{-9}$ and the maximum torque below $10^{-4}$, for four or more independent seeds on the grid $h_z\in[0.05,1.20]$ in steps of $0.025$. Each candidate is polished by quasi-Newton minimization and tested for dynamical stability through the lowest eigenvalue of $M(\mathbf k)$ on a coarse mesh, and the lowest-energy stable candidate is kept at each field. Because $E(h)=e_0-h\,m_z$ for a fixed texture, a candidate found at one field provides the variational bound $E_{\min}(h)\le E(h')-(h-h')m_z(h')$ at any other; the fields that failed this bound were re-seeded with the selected textures of their neighbors, which corrected the selection at $h_z=0.225$--$0.275$ and $0.95$--$0.98$ without further annealing.

A triangular skyrmion lattice is commensurate with an $L\times L$ rhombic cell only for $N=m^2+mn+n^2$ skyrmions, so $L=24$ admits $N=1,3,4,7,9,\ldots$ and the accessible densities $n_{\rm sk}=81N/L^2$ form a discrete set; $N=7$ is the lattice rotated by about $19^\circ$ with respect to the cell. The selected sequence is a helix for $h_z\le0.275$, $N=7$ ($n_{\rm sk}=0.984$) for $0.3\le h_z\le0.94$, then $N=4$, 3, 2 and 1 up to $h_z=1.12$ ($N=2$ is not a triangular arrangement in this cell), and the polarized state from $h_z=1.13$, where $\kappa_{xy}$ vanishes identically. Above $h_z\simeq1.04$ the polarized state has lower energy than every texture found, so the dilute lattices are metastable; we keep them because the frozen-texture calculation describes exactly the response of such an array, and because they provide five well-separated densities within one cell. The discreteness of $N$ is a finite-cell artifact, and the steps between plateaus in Fig.~\ref{fig:sm_fourier}(b) are not physical transitions.

Brillouin-zone integrals use $N_k\times N_k$ meshes. For the $9\times9$ cell we used $N_k=6$--80 on a fine field grid $h_z\in[0.02,0.28]$ (step 0.02) and a coarse grid $[0.1,2.8]$ (step 0.1). The $24\times24$ results use $N_k=10$, which agrees with $N_k=14$ to better than 0.6\% (typically 0.05\%) at seven test fields. At $k_BT=5$ we obtain $-\tilde\kappa_H=9.9$--$11.2$ for $N=7$, $18.7$--$18.9$ for $N=4$, $25.2$ for $N=3$, $38.5$--$38.7$ for $N=2$ and $72.0$--$72.5$ for $N=1$ [Fig.~\ref{fig:sm_fourier}(b)]. The $9\times9$ cell gives $9.6$--$10.6$ over $h_z=0.4$--1.0, about 4\% below the $N=7$ values at the same field, of which 1.6\% is the density difference and the rest follows from the orientation of the lattice in the cell. The product $|\tilde\kappa_H|n_{\rm sk}$ lies between 9.7 and 11 over the whole crystalline range [Fig.~\ref{fig:sm_fourier}(c)], and the collapse holds at all temperatures above $k_BT\simeq2$, with a spread of $\pm6\%$; below that it fails, the dilute lattices falling well below the dense ones, as expected when the thermal energy no longer covers the level structure.

\begin{figure}[t]
\centering
\includegraphics[width=\linewidth]{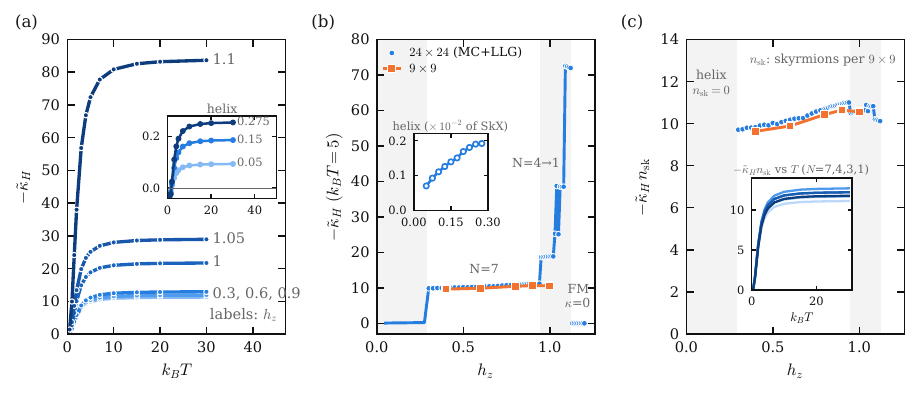}
\caption{Thermal Hall response of the clean periodic textures in a $24\times24$ magnetic cell ($N_k=10$, subtracted weight). (a) Temperature dependence at the indicated fields, labeled by $h_z$; the inset shows the helical phase on its own scale. (b) Field dependence at $k_BT=5$ on a linear scale; the inset magnifies the helical phase, two orders of magnitude below the crystal, and orange squares are the independent $9\times9$ calculation. Shading marks the helical, crystalline, dilute and polarized field intervals inferred from the selected textures, not measured phase boundaries; the steps within the dilute interval follow the commensurate values of $N$ and are a finite-cell artifact. (c) The product $-\tilde\kappa_H\,n_{\rm sk}$, which stays between 9.7 and 11.0 across the whole crystalline range, including the $9\times9$ cell; the inset shows the same product against temperature for $N=7$, 4, 3 and 1, so that the collapse is seen to hold for $k_BT\gtrsim2$ and to fail below it.}
\label{fig:sm_fourier}
\end{figure}

The inverse-density law in Fig.~\ref{fig:sm_fourier} is obtained directly from Eq.~\eqref{eq:sm_kubo}, without assuming Landau quantization. To understand its origin, define the energy-resolved cumulative Berry curvature
\begin{equation}
C(E)=\frac{1}{2\pi}\sum_{n\in+}\int_{\rm BZ}d^2k\,
\Omega^n_{xy}(\mathbf k)\,\Theta(E-E_{n\mathbf k}).
\label{eq:sm_cumul}
\end{equation}
This is a cumulative curvature rather than an integer invariant at energies cutting through bands. It requires no band tracking; at exact degeneracies the trace over the degenerate subspace is understood. Near degeneracies still require numerical care. Let $E_{\rm max}$ denote an energy above the positive spectrum. The zeroth-moment sum rule is $C(E_{\rm max})=0$. With $c_2[n_B(E)]=\pi^2/3-E/(k_BT)+\mathcal O((E/k_BT)^3)$, Eq.~\eqref{eq:sm_kubo} gives

\begin{align}
\tilde\kappa_H^\infty&=\frac{1}{2\pi J}\int_0^{E_{\rm max}} E\,dC(E)=-\frac{1}{2\pi J}\int_0^{E_{\rm max}} C(E)\,dE.
\label{eq:sm_cumul_area}
\end{align}

The second equality follows by integration by parts and the sum rule. It is exact in the high-temperature limit of the quadratic theory, without requiring flat bands. In particular, the compensating curvature near the top of the spectrum is included, rather than discarded. If $C(E;n_{\rm sk})\simeq\alpha(n_{\rm sk})f(E)$ with a density-independent shape $f$, then $\tilde\kappa_H^\infty$ scales with $\alpha$. The measured collapse below tests precisely this factorization.

At finite temperature the same integration by parts yields

\begin{equation}
\tilde\kappa_H(T)=-\frac{1}{2\pi J}\int_0^{E_{\rm max}}dE\,C(E)
\frac{x^2e^x}{(e^x-1)^2},
\label{eq:sm_cumul_T}
\end{equation}

with $x=\frac{E}{k_BT}$ provided the sum rule holds. The kernel tends to unity at high temperature and suppresses high-energy curvature at low temperature. A collapse restricted to part of the spectrum therefore need not imply an inverse-density law at every temperature.

In the local spin frame, the transverse magnon amplitude acquires a geometric gauge phase associated with the rotation of the classical magnetization~\cite{SM-VanHoogdalem2013}. In the smooth-texture, number-conserving continuum approximation the geometric field is $b(\mathbf r)=\mathbf n\cdot(\partial_x\mathbf n\times\partial_y\mathbf n)$, up to a global sign. Its integral over a unit-charge skyrmion has magnitude $4\pi$, i.e., two flux quanta in the convention where the quantum is $2\pi$. For a magnetic cell of area $A_{\rm m}=(\sqrt3/2)L^2$ (lattice spacing set to one), we distinguish $n_{\rm sk}^{\rm abs}=N/A_{\rm m}$ from the reported density $n_{\rm sk}=81N/L^2$. Thus $\bar b=4\pi n_{\rm sk}^{\rm abs}$ denotes the magnitude of the mean field.

Approximating this field as uniform and retaining the parabolic ferromagnetic dispersion gives the orbital Hamiltonian $D_s(-i\nabla-\mathbf a)^2$, where $D_s=3JS/2$ and $|\nabla\times\mathbf a|=\bar b$. It has Landau levels separated by $\Delta=\hbar\omega_c=2D_s\bar b$. The ideal levels have energies $E_j=\Delta(j+\tfrac12)$ up to a common energy shift. Each level contains $A_{\rm m}\bar b/(2\pi)=2N$ states per magnetic cell, or $2N$ Bloch bands when represented in that cell; their combined Chern number has magnitude one. In the sign convention of Fig.~4 of the main text, the rising staircase has positive unit steps. Dilution reduces both the spacing and the multiplicity per level, and increases the number of such multiplets in a fixed energy interval without increasing the total number of modes in a fixed cell. The resulting coarse-grained prediction is $C(E)\simeq E/\Delta$ in the energy range described by Landau quantization.

A finite lattice spectrum cannot consist solely of positive-Chern Landau levels: the compensating curvature must bring $C(E)$ back to zero. As a simple estimate, approximate $C(E)$ by $E/\Delta$ up to $W=9JS$, the ferromagnetic bandwidth, and place the compensating curvature at the upper edge. Inserting this triangular area in Eq.~\eqref{eq:sm_cumul_area} gives

\begin{equation}
-\tilde\kappa_H^\infty\simeq\frac{W^2}{4\pi J\hbar\omega_c}\propto\frac{1}{n_{\rm sk}}.
\label{eq:sm_landau}
\end{equation}

This is an estimate of the first moment of the complete spectrum, not a sum over positive-Chern levels alone. To compare with the response at $k_BT=5$ at the same temperature, the same triangular $C(E)$ is inserted in Eq.~\eqref{eq:sm_cumul_T}; this multiplies Eq.~\eqref{eq:sm_landau} by

\begin{equation}
\mathcal R(T)=\frac{2}{W^2}\int_0^W dE\,E\,\frac{x^2e^x}{(e^x-1)^2},\qquad x=\frac{E}{k_BT},
\end{equation}

which is $\mathcal R=0.878$ at $k_BT=5$ and $W=9J$. With this factor the estimate agrees with the computed response to within 4\% at all five densities (Table~\ref{tab:landau}), with no parameter adjusted. Most of the 10--20\% difference of the asymptotic estimate is therefore the thermal weight; the remainder may reflect the turnover of $C(E)$ below the upper edge and corrections to the uniform-field and parabolic-dispersion approximations.

\begin{table}[h]
\caption{Clean $24\times24$ response at $k_BT=5$ against the Landau-level estimate: asymptotic, Eq.~\eqref{eq:sm_landau}, and at the same temperature, $\mathcal R\times$Eq.~\eqref{eq:sm_landau} with $\mathcal R=0.878$. Nothing is fitted.}
\begin{ruledtabular}
\begin{tabular}{ccccccc}
$N$ & $h_z$ & $n_{\rm sk}$ & $\hbar\omega_c$ & Eq.~\eqref{eq:sm_landau} & at $k_BT=5$ & computed \\
\hline
7 & 0.3--0.94       & 0.984 & 0.53  & 12.2 & 10.7 & 9.9--11.2 \\
4 & 0.95--1.02      & 0.563 & 0.30  & 21.3 & 18.7 & 18.7--18.9 \\
3 & 1.03, 1.05      & 0.422 & 0.23  & 28.4 & 24.9 & 25.2 \\
2 & 1.04, 1.06--1.08 & 0.281 & 0.15  & 42.6 & 37.4 & 38.5--38.7 \\
1 & 1.09--1.12      & 0.141 & 0.076 & 85.3 & 74.9 & 72.0--72.5 \\
\end{tabular}
\end{ruledtabular}
\label{tab:landau}
\end{table}

The Landau interpretation can be tested without identifying individual multiplets by comparing the slope of Eq.~\eqref{eq:sm_cumul} with $1/\Delta$ and testing whether the normalized curves collapse.

Figure~4 of the main text shows that this is what the clean bands do. $C(E)$ rises linearly from the bottom of the magnon band to $E\simeq7J$, turns over, and returns to zero at the top of the band. The slopes are $dC/dE=2.01$, 3.82, 5.12, 7.76 and $15.07\,J^{-1}$ for $N=7$, 4, 3, 2 and 1, so that $(dC/dE)\,n_{\rm sk}=1.98$--$2.18$ is constant to about 5\% over a sevenfold range of density, against the parameter-free $n_{\rm sk}/(\hbar\omega_c)=1.861\,J^{-1}$. The measured-to-predicted slope ratios range from 1.06 to 1.17. Attributing the typical offset entirely to the stiffness would give $D_s^{\rm eff}\simeq1.3JS$ rather than the bare $1.5JS$; this is a parametrization of the discrepancy, not an independent determination of the stiffness. A flux of $2\pi$ per skyrmion would instead double the predicted slope, giving measured-to-predicted ratios of about 0.53--0.58. Two independent controls support the reading. The slope is the same at $h_z=0.3$ and 0.6, 2.012 and 2.009, as it must be if it is set by the density and not by the field. And $C(E)/(dC/dE)$ collapses onto a single curve for all five densities (Fig.~\ref{fig:sm_chern}), with $-\tilde\kappa_H^\infty/(dC/dE)=(5.7\pm0.1)J$: within the numerical accuracy, the shape is density independent and the high-temperature response inherits the inverse-density dependence of the measured slope. In the helical phase $C(E)$ stays below 1.3 at all energies and has no linear region. The saturated values give $|\tilde\kappa_H|n_{\rm sk}=11.2$--12.5, consistent with the $k_BT=5$ data, and they match the high-temperature limit of Fig.~\ref{fig:sm_fourier}(a) field by field (for instance $11.91$ against 11.87 at $h_z=0.6$, and $84.0$ against 83.6 at 1.1).

At $D=1$ the texture varies on the scale of a few atomic sites, and in the dilute regime the emergent field is concentrated near widely separated cores. The replacement of $b(\mathbf r)$ by its mean is therefore not a controlled approximation. The geometric flux alone does not fix the spectrum: spatial variations of the field, scalar potentials, DM terms and anomalous magnon terms can all alter it. For the uniform model the magnetic length is $\ell_b=1/\sqrt{\bar b}$ and the rms cyclotron radius in level $j$ is $\sqrt{2j+1}\,\ell_b$. For a triangular skyrmion array with spacing $a_{\rm sk}$, $\ell_b/a_{\rm sk}=\sqrt{\sqrt3/(8\pi)}\simeq0.263$. Higher levels thus probe longer orbital scales, which could help explain the coarse-grained behavior, but does not establish homogenization of the field. The agreement in slope is evidence for a Landau-like organization of the spectral curvature, not proof of equally spaced or individually resolved Landau levels in the microscopic Bogoliubov spectrum.

The uniform-field estimate extrapolates to a singular clean limit as $n_{\rm sk}\to0$, whereas the polarized state has identically zero response. The calculated densities do not establish this divergence: at fixed core size the field becomes increasingly localized as the array dilutes, and the approximation may break down. Finite lifetime broadening could also cut off the enhancement when $\omega_c\tau\lesssim1$, but no lifetime or crossover scale is extracted from the present static calculation.

Two numerical remarks. The raw $C(E)$ swings by $\pm4\times10^5$ between near-degenerate partners whose curvatures cancel, so Figs.~4 of the main text and~\ref{fig:sm_chern} show $C(E)$ convolved with a Gaussian of width $0.15J$; the fitted slopes are unchanged between 0.05 and $0.4J$. For the unsmoothed discrete spectrum the area can be evaluated exactly by summing the rectangular intervals between successive sorted energies (summation by parts), or directly as the first moment. A generic trapezoidal rule need not respect the discontinuities and cancellation between near-degenerate partners; in one test at $h_z=0.6$ it returns $-81.7$ instead of $-11.33$ for the normalized response.

\begin{figure}[t]
\centering
\includegraphics[width=0.6\linewidth]{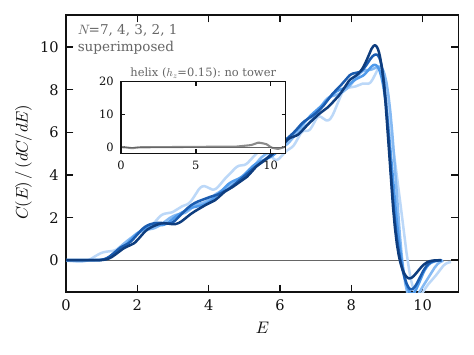}
\caption{Collapse of the cumulative Berry curvature of the clean $24\times24$ textures, Eq.~\eqref{eq:sm_cumul}, smoothed over $0.15J$: $C(E)$ divided by its own slope for the five commensurate densities, $N=7$, 4, 3, 2 and 1 [the unnormalized curves and slopes are shown in Fig.~4 of the main text]. The approximate collapse shows that the high-temperature response scales with the measured slope. Inset: the helical state at $h_z=0.15$, which on the scale of Fig.~4(a) of the main text would be indistinguishable from zero; magnified here, it has no linear region.}
\label{fig:sm_chern}
\end{figure}

In the helical phase $-\tilde\kappa_H$ grows smoothly from $0.068$ at $h_z=0.05$ to $0.192$ at $0.275$, two orders of magnitude below the crystal, and jumps by a factor of about 100 between $h_z=0.275$ and $0.3$. The Colpa factorization requires a regularization $\epsilon_{\rm reg}$ added to $M(\mathbf k)$ when the spectrum has very soft modes. In the crystalline range $\epsilon_{\rm reg}=10^{-6}$ suffices, except at $h_z=1.08$, where it was raised to $10^{-3}$; varying it over $10^{-6}$--$10^{-3}$ there changes $\tilde\kappa_H$ by less than 0.2\%. The helical phase needs $10^{-3}$ for $h_z\le0.2$, $10^{-4}$ at 0.225 and 0.25 and $10^{-5}$ at 0.275, because the sliding (phason) mode of the helix is a genuine Goldstone mode; the dependence of the helical values on $\epsilon_{\rm reg}$ has not been checked independently, and we use them only to establish that the helical response is negligible compared with the crystal.

Two thermal weights were evaluated throughout: $c_2$ directly, and $c_2-\pi^2/3$, which assumes the sum rule $\sum_n\int d^2k\,\Omega^n_{xy}=0$. In the crystalline range the two agree to better than $10^{-3}$, which is a direct check that the sum rule holds there and that subtracting $\pi^2/3$ is a variance reduction rather than an imposed saturation. In the helical phase they do not agree: the unsubtracted form returns $+3.79$ at $h_z=0.225$ and $+0.92$ at 0.275, against $-0.18$ and $-0.19$ for the subtracted one. The soft phason mode, together with the regularization, displaces the low-energy part of the spectrum enough to spoil the unsubtracted sum. All values reported here use the subtracted form.

\begin{figure}[t]
\centering
\includegraphics[width=\linewidth]{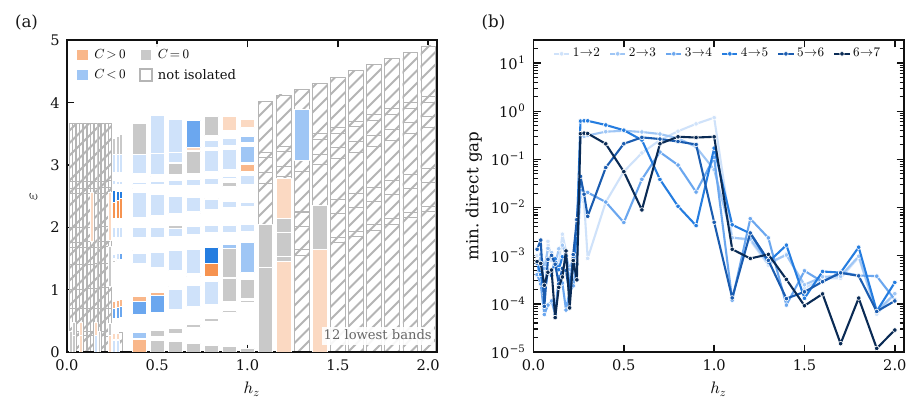}
\caption{Low-energy magnon spectrum of the clean textures in the $9\times9$ cell versus field ($N_k=40$). (a) Energy intervals of the twelve lowest positive-energy bands over the whole mesh, colored by their integer Chern number when the band is isolated (orange positive, blue negative, gray zero, darker for larger $|C|$); hatched bands do not satisfy the isolation or convergence criterion, which does not imply trivial topology. (b) Minimum direct gaps between adjacent bands. Small gaps must be checked at higher momentum resolution before being associated with band touchings. The $24\times24$ cell carries 576 bands and is not resolved in this form; its response is reported in Figs.~\ref{fig:sm_fourier} and~\ref{fig:sm_chern}.}
\label{fig:sm_bands}
\end{figure}
%

\section{Static textures and range of validity}
\label{sec:sm_static}

All results refer to magnons on textures relaxed at zero temperature. Temperature enters only through the Bose occupation; it changes neither the texture, nor the skyrmion size or positions, and magnon--magnon interactions are not included. The description is appropriate when skyrmion motion is slow compared with magnon periods. In low-pinning films, thermally driven displacements of micrometer-sized skyrmions are observed on time scales of seconds~\cite{SM-Zazvorka2019}; for the much smaller skyrmions of the present model the motion is faster, but translational motion remains overdamped and slow compared with magnon periods. Each instantaneous configuration of a fluctuating array is then a static texture for the magnons, and the response of the array is an average over configurations weighted by their thermal probabilities. That ensemble differs from the average over frozen disorder realizations performed here, whose weights are set by the preparation protocol and the impurity distribution.

Two regimes fall outside the calculation: the thermal renormalization of the texture itself, including critical fluctuations near the boundary of the skyrmion phase, which drive the topological Hall response of conduction electrons in Ref.~\cite{SM-Raju2021}; and weakly pinned arrays at high field and finite temperature, where the field shrinks the skyrmions, leaves room for their thermal motion and drives the array through a hexatic regime towards a liquid~\cite{SM-Gruber2025,SM-Ge2023}. Such arrays are annealed, and the temperature dependence of their response cannot be read from a single frozen texture. Whether positional fluctuations at fixed skyrmion number and size change the response appreciably is open: our data show that perturbations that leave the number almost unchanged can reduce the response by more than an order of magnitude, although varying the impurity anisotropy is not equivalent to displacing skyrmions of fixed profile. Averaging over textures sampled from skyrmion dynamics, for instance with the pair potentials of Ref.~\cite{SM-Ge2023}, would address it.


\begin{thebibliography}{50}%
\makeatletter
\providecommand \@ifxundefined [1]{%
 \@ifx{#1\undefined}
}%
\providecommand \@ifnum [1]{%
 \ifnum #1\expandafter \@firstoftwo
 \else \expandafter \@secondoftwo
 \fi
}%
\providecommand \@ifx [1]{%
 \ifx #1\expandafter \@firstoftwo
 \else \expandafter \@secondoftwo
 \fi
}%
\providecommand \natexlab [1]{#1}%
\providecommand \enquote  [1]{``#1''}%
\providecommand \bibnamefont  [1]{#1}%
\providecommand \bibfnamefont [1]{#1}%
\providecommand \citenamefont [1]{#1}%
\providecommand \href@noop [0]{\@secondoftwo}%
\providecommand \href [0]{\begingroup \@sanitize@url \@href}%
\providecommand \@href[1]{\@@startlink{#1}\@@href}%
\providecommand \@@href[1]{\endgroup#1\@@endlink}%
\providecommand \@sanitize@url [0]{\catcode `\\12\catcode `\$12\catcode
  `\&12\catcode `\#12\catcode `\^12\catcode `\_12\catcode `\%12\relax}%
\providecommand \@@startlink[1]{}%
\providecommand \@@endlink[0]{}%
\providecommand \url  [0]{\begingroup\@sanitize@url \@url }%
\providecommand \@url [1]{\endgroup\@href {#1}{\urlprefix }}%
\providecommand \urlprefix  [0]{URL }%
\providecommand \Eprint [0]{\href }%
\providecommand \doibase [0]{https://doi.org/}%
\providecommand \selectlanguage [0]{\@gobble}%
\providecommand \bibinfo  [0]{\@secondoftwo}%
\providecommand \bibfield  [0]{\@secondoftwo}%
\providecommand \translation [1]{[#1]}%
\providecommand \BibitemOpen [0]{}%
\providecommand \bibitemStop [0]{}%
\providecommand \bibitemNoStop [0]{.\EOS\space}%
\providecommand \EOS [0]{\spacefactor3000\relax}%
\providecommand \BibitemShut  [1]{\csname bibitem#1\endcsname}%
\let\auto@bib@innerbib\@empty
\bibitem [{\citenamefont {Onose}\ \emph {et~al.}(2010)\citenamefont {Onose},
  \citenamefont {Ideue}, \citenamefont {Katsura}, \citenamefont {Shiomi},
  \citenamefont {Nagaosa},\ and\ \citenamefont {Tokura}}]{Onose2010}%
  \BibitemOpen
  \bibfield  {author} {\bibinfo {author} {\bibfnamefont {Y.}~\bibnamefont
  {Onose}}, \bibinfo {author} {\bibfnamefont {T.}~\bibnamefont {Ideue}},
  \bibinfo {author} {\bibfnamefont {H.}~\bibnamefont {Katsura}}, \bibinfo
  {author} {\bibfnamefont {Y.}~\bibnamefont {Shiomi}}, \bibinfo {author}
  {\bibfnamefont {N.}~\bibnamefont {Nagaosa}},\ and\ \bibinfo {author}
  {\bibfnamefont {Y.}~\bibnamefont {Tokura}},\ }\bibfield  {title} {\bibinfo
  {title} {{Observation of the Magnon Hall Effect}},\ }\href
  {https://doi.org/10.1126/science.1188260} {\bibfield  {journal} {\bibinfo
  {journal} {Science}\ }\textbf {\bibinfo {volume} {329}},\ \bibinfo {pages}
  {297} (\bibinfo {year} {2010})}\BibitemShut {NoStop}%
\bibitem [{\citenamefont {Matsumoto}\ and\ \citenamefont
  {Murakami}(2011)}]{Matsumoto2011b}%
  \BibitemOpen
  \bibfield  {author} {\bibinfo {author} {\bibfnamefont {R.}~\bibnamefont
  {Matsumoto}}\ and\ \bibinfo {author} {\bibfnamefont {S.}~\bibnamefont
  {Murakami}},\ }\bibfield  {title} {\bibinfo {title} {{Rotational motion of
  magnons and the thermal Hall effect}},\ }\href
  {https://doi.org/10.1103/PhysRevB.84.184406} {\bibfield  {journal} {\bibinfo
  {journal} {Physical Review B}\ }\textbf {\bibinfo {volume} {84}},\ \bibinfo
  {pages} {184406} (\bibinfo {year} {2011})}\BibitemShut {NoStop}%
\bibitem [{\citenamefont {Mook}\ \emph {et~al.}(2014)\citenamefont {Mook},
  \citenamefont {Henk},\ and\ \citenamefont {Mertig}}]{Mook2014}%
  \BibitemOpen
  \bibfield  {author} {\bibinfo {author} {\bibfnamefont {A.}~\bibnamefont
  {Mook}}, \bibinfo {author} {\bibfnamefont {J.}~\bibnamefont {Henk}},\ and\
  \bibinfo {author} {\bibfnamefont {I.}~\bibnamefont {Mertig}},\ }\bibfield
  {title} {\bibinfo {title} {Edge states in topological magnon insulators},\
  }\href {https://doi.org/10.1103/PhysRevB.90.024412} {\bibfield  {journal}
  {\bibinfo  {journal} {Phys. Rev. B}\ }\textbf {\bibinfo {volume} {90}},\
  \bibinfo {pages} {024412} (\bibinfo {year} {2014})}\BibitemShut {NoStop}%
\bibitem [{\citenamefont {G{\'o}mez~Albarrac{\'\i}n}\ \emph
  {et~al.}(2021)\citenamefont {G{\'o}mez~Albarrac{\'\i}n}, \citenamefont
  {Rosales},\ and\ \citenamefont {Pujol}}]{albarracin2021chiral}%
  \BibitemOpen
  \bibfield  {author} {\bibinfo {author} {\bibfnamefont {F.}~\bibnamefont
  {G{\'o}mez~Albarrac{\'\i}n}}, \bibinfo {author} {\bibfnamefont {H.~D.}\
  \bibnamefont {Rosales}},\ and\ \bibinfo {author} {\bibfnamefont
  {P.}~\bibnamefont {Pujol}},\ }\bibfield  {title} {\bibinfo {title} {Chiral
  phase transition and thermal hall effect in an anisotropic spin model on the
  kagome lattice},\ }\href
  {https://doi.org/https://doi.org/10.1103/PhysRevB.103.054405} {\bibfield
  {journal} {\bibinfo  {journal} {Phys. Rev. B}\ }\textbf {\bibinfo {volume}
  {103}},\ \bibinfo {pages} {054405} (\bibinfo {year} {2021})}\BibitemShut
  {NoStop}%
\bibitem [{\citenamefont {van Hoogdalem}\ \emph {et~al.}(2013)\citenamefont
  {van Hoogdalem}, \citenamefont {Tserkovnyak},\ and\ \citenamefont
  {Loss}}]{VanHoogdalem2013}%
  \BibitemOpen
  \bibfield  {author} {\bibinfo {author} {\bibfnamefont {K.~A.}\ \bibnamefont
  {van Hoogdalem}}, \bibinfo {author} {\bibfnamefont {Y.}~\bibnamefont
  {Tserkovnyak}},\ and\ \bibinfo {author} {\bibfnamefont {D.}~\bibnamefont
  {Loss}},\ }\bibfield  {title} {\bibinfo {title} {{Magnetic texture-induced
  thermal Hall effects}},\ }\href {https://doi.org/10.1103/PhysRevB.87.024402}
  {\bibfield  {journal} {\bibinfo  {journal} {Physical Review B}\ }\textbf
  {\bibinfo {volume} {87}},\ \bibinfo {pages} {024402} (\bibinfo {year}
  {2013})}\BibitemShut {NoStop}%
\bibitem [{\citenamefont {Sch{\"u}tte}\ and\ \citenamefont
  {Garst}(2014)}]{Schutte2014}%
  \BibitemOpen
  \bibfield  {author} {\bibinfo {author} {\bibfnamefont {C.}~\bibnamefont
  {Sch{\"u}tte}}\ and\ \bibinfo {author} {\bibfnamefont {M.}~\bibnamefont
  {Garst}},\ }\bibfield  {title} {\bibinfo {title} {{Magnon-skyrmion scattering
  in chiral magnets}},\ }\href {https://doi.org/10.1103/PhysRevB.90.094423}
  {\bibfield  {journal} {\bibinfo  {journal} {Physical Review B}\ }\textbf
  {\bibinfo {volume} {90}},\ \bibinfo {pages} {094423} (\bibinfo {year}
  {2014})}\BibitemShut {NoStop}%
\bibitem [{\citenamefont {D\'{\i}az}\ \emph {et~al.}(2020)\citenamefont
  {D\'{\i}az}, \citenamefont {Hirosawa}, \citenamefont {Klinovaja},\ and\
  \citenamefont {Loss}}]{diazPRB2020}%
  \BibitemOpen
  \bibfield  {author} {\bibinfo {author} {\bibfnamefont {S.~A.}\ \bibnamefont
  {D\'{\i}az}}, \bibinfo {author} {\bibfnamefont {T.}~\bibnamefont {Hirosawa}},
  \bibinfo {author} {\bibfnamefont {J.}~\bibnamefont {Klinovaja}},\ and\
  \bibinfo {author} {\bibfnamefont {D.}~\bibnamefont {Loss}},\ }\bibfield
  {title} {\bibinfo {title} {Chiral magnonic edge states in ferromagnetic
  skyrmion crystals controlled by magnetic fields},\ }\href
  {https://doi.org/10.1103/PhysRevResearch.2.013231} {\bibfield  {journal}
  {\bibinfo  {journal} {Phys. Rev. Res.}\ }\textbf {\bibinfo {volume} {2}},\
  \bibinfo {pages} {013231} (\bibinfo {year} {2020})}\BibitemShut {NoStop}%
\bibitem [{\citenamefont {Mook}\ \emph {et~al.}(2017)\citenamefont {Mook},
  \citenamefont {G{\"o}bel}, \citenamefont {Henk},\ and\ \citenamefont
  {Mertig}}]{Mook2017}%
  \BibitemOpen
  \bibfield  {author} {\bibinfo {author} {\bibfnamefont {A.}~\bibnamefont
  {Mook}}, \bibinfo {author} {\bibfnamefont {B.}~\bibnamefont {G{\"o}bel}},
  \bibinfo {author} {\bibfnamefont {J.}~\bibnamefont {Henk}},\ and\ \bibinfo
  {author} {\bibfnamefont {I.}~\bibnamefont {Mertig}},\ }\bibfield  {title}
  {\bibinfo {title} {{Magnon transport in noncollinear spin textures:
  Anisotropies and topological magnon Hall effects}},\ }\href
  {https://doi.org/10.1103/PhysRevB.95.020401} {\bibfield  {journal} {\bibinfo
  {journal} {Physical Review B}\ }\textbf {\bibinfo {volume} {95}},\ \bibinfo
  {pages} {020401} (\bibinfo {year} {2017})}\BibitemShut {NoStop}%
\bibitem [{\citenamefont {Kim}\ \emph {et~al.}(2019)\citenamefont {Kim},
  \citenamefont {Nakata}, \citenamefont {Loss},\ and\ \citenamefont
  {Tserkovnyak}}]{Kim2019}%
  \BibitemOpen
  \bibfield  {author} {\bibinfo {author} {\bibfnamefont {S.~K.}\ \bibnamefont
  {Kim}}, \bibinfo {author} {\bibfnamefont {K.}~\bibnamefont {Nakata}},
  \bibinfo {author} {\bibfnamefont {D.}~\bibnamefont {Loss}},\ and\ \bibinfo
  {author} {\bibfnamefont {Y.}~\bibnamefont {Tserkovnyak}},\ }\bibfield
  {title} {\bibinfo {title} {{Tunable Magnonic Thermal Hall Effect in Skyrmion
  Crystal Phases of Ferrimagnets}},\ }\href
  {https://doi.org/10.1103/PhysRevLett.122.057204} {\bibfield  {journal}
  {\bibinfo  {journal} {Physical Review Letters}\ }\textbf {\bibinfo {volume}
  {122}},\ \bibinfo {pages} {057204} (\bibinfo {year} {2019})}\BibitemShut
  {NoStop}%
\bibitem [{\citenamefont {Nakata}\ and\ \citenamefont
  {Kim}(2021)}]{NakataKim2021}%
  \BibitemOpen
  \bibfield  {author} {\bibinfo {author} {\bibfnamefont {K.}~\bibnamefont
  {Nakata}}\ and\ \bibinfo {author} {\bibfnamefont {S.~K.}\ \bibnamefont
  {Kim}},\ }\bibfield  {title} {\bibinfo {title} {{Topological Hall Effects of
  Magnons in Ferrimagnets}},\ }\href {https://doi.org/10.7566/JPSJ.90.081004}
  {\bibfield  {journal} {\bibinfo  {journal} {Journal of the Physical Society
  of Japan}\ }\textbf {\bibinfo {volume} {90}},\ \bibinfo {pages} {081004}
  (\bibinfo {year} {2021})}\BibitemShut {NoStop}%
\bibitem [{\citenamefont {Akazawa}\ \emph {et~al.}(2022)\citenamefont
  {Akazawa}, \citenamefont {Lee}, \citenamefont {Takeda}, \citenamefont
  {Fujima}, \citenamefont {Tokunaga}, \citenamefont {Arima}, \citenamefont
  {Han},\ and\ \citenamefont {Yamashita}}]{Akazawa2022}%
  \BibitemOpen
  \bibfield  {author} {\bibinfo {author} {\bibfnamefont {M.}~\bibnamefont
  {Akazawa}}, \bibinfo {author} {\bibfnamefont {H.-Y.}\ \bibnamefont {Lee}},
  \bibinfo {author} {\bibfnamefont {H.}~\bibnamefont {Takeda}}, \bibinfo
  {author} {\bibfnamefont {Y.}~\bibnamefont {Fujima}}, \bibinfo {author}
  {\bibfnamefont {Y.}~\bibnamefont {Tokunaga}}, \bibinfo {author}
  {\bibfnamefont {T.-h.}\ \bibnamefont {Arima}}, \bibinfo {author}
  {\bibfnamefont {J.~H.}\ \bibnamefont {Han}},\ and\ \bibinfo {author}
  {\bibfnamefont {M.}~\bibnamefont {Yamashita}},\ }\bibfield  {title} {\bibinfo
  {title} {{Topological thermal Hall effect of magnons in magnetic skyrmion
  lattice}},\ }\href {https://doi.org/10.1103/PhysRevResearch.4.043085}
  {\bibfield  {journal} {\bibinfo  {journal} {Physical Review Research}\
  }\textbf {\bibinfo {volume} {4}},\ \bibinfo {pages} {043085} (\bibinfo {year}
  {2022})}\BibitemShut {NoStop}%
\bibitem [{\citenamefont {Weber}\ \emph {et~al.}(2022)\citenamefont {Weber},
  \citenamefont {Fobes}, \citenamefont {Waizner}, \citenamefont {Steffens},
  \citenamefont {Tucker}, \citenamefont {B\"{o}hm}, \citenamefont {Beddrich},
  \citenamefont {Franz}, \citenamefont {Gabold}, \citenamefont {Bewley},
  \citenamefont {Voneshen}, \citenamefont {Skoulatos}, \citenamefont {Georgii},
  \citenamefont {Ehlers}, \citenamefont {Bauer}, \citenamefont {Pfleiderer},
  \citenamefont {B\"{o}ni}, \citenamefont {Janoschek},\ and\ \citenamefont
  {Garst}}]{Weber2022}%
  \BibitemOpen
  \bibfield  {author} {\bibinfo {author} {\bibfnamefont {T.}~\bibnamefont
  {Weber}}, \bibinfo {author} {\bibfnamefont {D.~M.}\ \bibnamefont {Fobes}},
  \bibinfo {author} {\bibfnamefont {J.}~\bibnamefont {Waizner}}, \bibinfo
  {author} {\bibfnamefont {P.}~\bibnamefont {Steffens}}, \bibinfo {author}
  {\bibfnamefont {G.~S.}\ \bibnamefont {Tucker}}, \bibinfo {author}
  {\bibfnamefont {M.}~\bibnamefont {B\"{o}hm}}, \bibinfo {author}
  {\bibfnamefont {L.}~\bibnamefont {Beddrich}}, \bibinfo {author}
  {\bibfnamefont {C.}~\bibnamefont {Franz}}, \bibinfo {author} {\bibfnamefont
  {H.}~\bibnamefont {Gabold}}, \bibinfo {author} {\bibfnamefont
  {R.}~\bibnamefont {Bewley}}, \bibinfo {author} {\bibfnamefont
  {D.}~\bibnamefont {Voneshen}}, \bibinfo {author} {\bibfnamefont
  {M.}~\bibnamefont {Skoulatos}}, \bibinfo {author} {\bibfnamefont
  {R.}~\bibnamefont {Georgii}}, \bibinfo {author} {\bibfnamefont
  {G.}~\bibnamefont {Ehlers}}, \bibinfo {author} {\bibfnamefont
  {A.}~\bibnamefont {Bauer}}, \bibinfo {author} {\bibfnamefont
  {C.}~\bibnamefont {Pfleiderer}}, \bibinfo {author} {\bibfnamefont
  {P.}~\bibnamefont {B\"{o}ni}}, \bibinfo {author} {\bibfnamefont
  {M.}~\bibnamefont {Janoschek}},\ and\ \bibinfo {author} {\bibfnamefont
  {M.}~\bibnamefont {Garst}},\ }\bibfield  {title} {\bibinfo {title}
  {Topological magnon band structure of emergent landau levels in a skyrmion
  lattice},\ }\href {https://doi.org/10.1126/science.abe4441} {\bibfield
  {journal} {\bibinfo  {journal} {Science}\ }\textbf {\bibinfo {volume}
  {375}},\ \bibinfo {pages} {1025–1030} (\bibinfo {year} {2022})}\BibitemShut
  {NoStop}%
\bibitem [{\citenamefont {Reichhardt}\ \emph {et~al.}(2022)\citenamefont
  {Reichhardt}, \citenamefont {Reichhardt},\ and\ \citenamefont
  {Milo{\v{s}}evi{\'c}}}]{Reichhardt2022}%
  \BibitemOpen
  \bibfield  {author} {\bibinfo {author} {\bibfnamefont {C.}~\bibnamefont
  {Reichhardt}}, \bibinfo {author} {\bibfnamefont {C.~J.~O.}\ \bibnamefont
  {Reichhardt}},\ and\ \bibinfo {author} {\bibfnamefont {M.~V.}\ \bibnamefont
  {Milo{\v{s}}evi{\'c}}},\ }\bibfield  {title} {\bibinfo {title} {Statics and
  dynamics of skyrmions interacting with disorder and nanostructures},\ }\href
  {https://doi.org/10.1103/RevModPhys.94.035005} {\bibfield  {journal}
  {\bibinfo  {journal} {Reviews of Modern Physics}\ }\textbf {\bibinfo {volume}
  {94}},\ \bibinfo {pages} {035005} (\bibinfo {year} {2022})}\BibitemShut
  {NoStop}%
\bibitem [{\citenamefont {Rosales}\ \emph {et~al.}(2023)\citenamefont
  {Rosales}, \citenamefont {G{\'o}mez~Albarrac{\'\i}n}, \citenamefont {Pujol},\
  and\ \citenamefont {Jaubert}}]{rosales2023skyrmion}%
  \BibitemOpen
  \bibfield  {author} {\bibinfo {author} {\bibfnamefont {H.~D.}\ \bibnamefont
  {Rosales}}, \bibinfo {author} {\bibfnamefont {F.~A.}\ \bibnamefont
  {G{\'o}mez~Albarrac{\'\i}n}}, \bibinfo {author} {\bibfnamefont
  {P.}~\bibnamefont {Pujol}},\ and\ \bibinfo {author} {\bibfnamefont {L.~D.}\
  \bibnamefont {Jaubert}},\ }\bibfield  {title} {\bibinfo {title} {Skyrmion
  fluid and bimeron glass protected by a chiral spin liquid on a kagome
  lattice},\ }\href
  {https://doi.org/https://doi.org/10.1103/PhysRevLett.130.106703} {\bibfield
  {journal} {\bibinfo  {journal} {Phys. Rev. Lett.}\ }\textbf {\bibinfo
  {volume} {130}},\ \bibinfo {pages} {106703} (\bibinfo {year}
  {2023})}\BibitemShut {NoStop}%
\bibitem [{\citenamefont {G{\'o}mez~Albarrac{\'\i}n}\ \emph
  {et~al.}(2024)\citenamefont {G{\'o}mez~Albarrac{\'\i}n}, \citenamefont
  {Rosales}, \citenamefont {Udagawa}, \citenamefont {Pujol},\ and\
  \citenamefont {Jaubert}}]{gomez2024chiral}%
  \BibitemOpen
  \bibfield  {author} {\bibinfo {author} {\bibfnamefont {F.~A.}\ \bibnamefont
  {G{\'o}mez~Albarrac{\'\i}n}}, \bibinfo {author} {\bibfnamefont {H.~D.}\
  \bibnamefont {Rosales}}, \bibinfo {author} {\bibfnamefont {M.}~\bibnamefont
  {Udagawa}}, \bibinfo {author} {\bibfnamefont {P.}~\bibnamefont {Pujol}},\
  and\ \bibinfo {author} {\bibfnamefont {L.~D.}\ \bibnamefont {Jaubert}},\
  }\bibfield  {title} {\bibinfo {title} {From chiral spin liquids to skyrmion
  fluids and crystals, and their interplay with itinerant electrons},\ }\href
  {https://doi.org/https://doi.org/10.1103/PhysRevB.109.064426} {\bibfield
  {journal} {\bibinfo  {journal} {Phys. Rev. B}\ }\textbf {\bibinfo {volume}
  {109}},\ \bibinfo {pages} {064426} (\bibinfo {year} {2024})}\BibitemShut
  {NoStop}%
\bibitem [{\citenamefont {Iroulart}\ \emph {et~al.}(2024)\citenamefont
  {Iroulart}, \citenamefont {G{\'o}mez~Albarrac{\'i}n},\ and\ \citenamefont
  {Rosales}}]{Iroulart2024}%
  \BibitemOpen
  \bibfield  {author} {\bibinfo {author} {\bibfnamefont {E.}~\bibnamefont
  {Iroulart}}, \bibinfo {author} {\bibfnamefont {F.~A.}\ \bibnamefont
  {G{\'o}mez~Albarrac{\'i}n}},\ and\ \bibinfo {author} {\bibfnamefont {H.~D.}\
  \bibnamefont {Rosales}},\ }\bibfield  {title} {\bibinfo {title} {Probing
  random-bond disorder effects on ferromagnetic skyrmion arrays},\ }\href
  {https://doi.org/10.1103/PhysRevB.110.155152} {\bibfield  {journal} {\bibinfo
   {journal} {Phys. Rev. B}\ }\textbf {\bibinfo {volume} {110}},\ \bibinfo
  {pages} {155152} (\bibinfo {year} {2024})}\BibitemShut {NoStop}%
\bibitem [{\citenamefont {Karube}\ \emph {et~al.}(2018)\citenamefont {Karube},
  \citenamefont {White}, \citenamefont {Morikawa}, \citenamefont {Dewhurst},
  \citenamefont {Cubitt}, \citenamefont {Kikkawa}, \citenamefont {Yu},
  \citenamefont {Tokunaga}, \citenamefont {Arima}, \citenamefont {Rønnow},
  \citenamefont {Tokura},\ and\ \citenamefont {Taguchi}}]{Karube2018}%
  \BibitemOpen
  \bibfield  {author} {\bibinfo {author} {\bibfnamefont {K.}~\bibnamefont
  {Karube}}, \bibinfo {author} {\bibfnamefont {J.~S.}\ \bibnamefont {White}},
  \bibinfo {author} {\bibfnamefont {D.}~\bibnamefont {Morikawa}}, \bibinfo
  {author} {\bibfnamefont {C.~D.}\ \bibnamefont {Dewhurst}}, \bibinfo {author}
  {\bibfnamefont {R.}~\bibnamefont {Cubitt}}, \bibinfo {author} {\bibfnamefont
  {A.}~\bibnamefont {Kikkawa}}, \bibinfo {author} {\bibfnamefont
  {X.}~\bibnamefont {Yu}}, \bibinfo {author} {\bibfnamefont {Y.}~\bibnamefont
  {Tokunaga}}, \bibinfo {author} {\bibfnamefont {T.-h.}\ \bibnamefont {Arima}},
  \bibinfo {author} {\bibfnamefont {H.~M.}\ \bibnamefont {Rønnow}}, \bibinfo
  {author} {\bibfnamefont {Y.}~\bibnamefont {Tokura}},\ and\ \bibinfo {author}
  {\bibfnamefont {Y.}~\bibnamefont {Taguchi}},\ }\bibfield  {title} {\bibinfo
  {title} {Disordered skyrmion phase stabilized by magnetic frustration in a
  chiral magnet},\ }\bibfield  {journal} {\bibinfo  {journal} {Science
  Advances}\ }\textbf {\bibinfo {volume} {4}},\ \href
  {https://doi.org/10.1126/sciadv.aar7043} {10.1126/sciadv.aar7043} (\bibinfo
  {year} {2018})\BibitemShut {NoStop}%
\bibitem [{\citenamefont {Hoshino}\ and\ \citenamefont
  {Nagaosa}(2018)}]{Hoshino2018}%
  \BibitemOpen
  \bibfield  {author} {\bibinfo {author} {\bibfnamefont {S.}~\bibnamefont
  {Hoshino}}\ and\ \bibinfo {author} {\bibfnamefont {N.}~\bibnamefont
  {Nagaosa}},\ }\bibfield  {title} {\bibinfo {title} {Theory of the magnetic
  skyrmion glass},\ }\href {https://doi.org/10.1103/PhysRevB.97.024413}
  {\bibfield  {journal} {\bibinfo  {journal} {Phys. Rev. B}\ }\textbf {\bibinfo
  {volume} {97}},\ \bibinfo {pages} {024413} (\bibinfo {year}
  {2018})}\BibitemShut {NoStop}%
\bibitem [{\citenamefont {Gilbert}\ \emph {et~al.}(2019)\citenamefont
  {Gilbert}, \citenamefont {Grutter}, \citenamefont {Neves}, \citenamefont
  {Shu}, \citenamefont {Zimanyi}, \citenamefont {Maranville}, \citenamefont
  {Chou}, \citenamefont {Krycka}, \citenamefont {Butch}, \citenamefont
  {Huang},\ and\ \citenamefont {Borchers}}]{Gilbert2019}%
  \BibitemOpen
  \bibfield  {author} {\bibinfo {author} {\bibfnamefont {D.~A.}\ \bibnamefont
  {Gilbert}}, \bibinfo {author} {\bibfnamefont {A.~J.}\ \bibnamefont
  {Grutter}}, \bibinfo {author} {\bibfnamefont {P.~M.}\ \bibnamefont {Neves}},
  \bibinfo {author} {\bibfnamefont {G.-J.}\ \bibnamefont {Shu}}, \bibinfo
  {author} {\bibfnamefont {G.}~\bibnamefont {Zimanyi}}, \bibinfo {author}
  {\bibfnamefont {B.~B.}\ \bibnamefont {Maranville}}, \bibinfo {author}
  {\bibfnamefont {F.-C.}\ \bibnamefont {Chou}}, \bibinfo {author}
  {\bibfnamefont {K.}~\bibnamefont {Krycka}}, \bibinfo {author} {\bibfnamefont
  {N.~P.}\ \bibnamefont {Butch}}, \bibinfo {author} {\bibfnamefont
  {S.}~\bibnamefont {Huang}},\ and\ \bibinfo {author} {\bibfnamefont {J.~A.}\
  \bibnamefont {Borchers}},\ }\bibfield  {title} {\bibinfo {title}
  {Precipitating ordered skyrmion lattices from helical spaghetti and granular
  powders},\ }\href {https://doi.org/10.1103/PhysRevMaterials.3.014408}
  {\bibfield  {journal} {\bibinfo  {journal} {Phys. Rev. Mater.}\ }\textbf
  {\bibinfo {volume} {3}},\ \bibinfo {pages} {014408} (\bibinfo {year}
  {2019})}\BibitemShut {NoStop}%
\bibitem [{\citenamefont {Z{\'a}zvorka}\ \emph {et~al.}(2019)\citenamefont
  {Z{\'a}zvorka}, \citenamefont {Jakobs}, \citenamefont {Heinze}, \citenamefont
  {Keil}, \citenamefont {Kromin}, \citenamefont {Jaiswal}, \citenamefont
  {Litzius}, \citenamefont {Jakob}, \citenamefont {Virnau}, \citenamefont
  {Pinna}, \citenamefont {Everschor-Sitte}, \citenamefont {R{\'o}zsa},
  \citenamefont {Donges}, \citenamefont {Nowak},\ and\ \citenamefont
  {Kl{\"a}ui}}]{Zazvorka2019}%
  \BibitemOpen
  \bibfield  {author} {\bibinfo {author} {\bibfnamefont {J.}~\bibnamefont
  {Z{\'a}zvorka}}, \bibinfo {author} {\bibfnamefont {F.}~\bibnamefont
  {Jakobs}}, \bibinfo {author} {\bibfnamefont {D.}~\bibnamefont {Heinze}},
  \bibinfo {author} {\bibfnamefont {N.}~\bibnamefont {Keil}}, \bibinfo {author}
  {\bibfnamefont {S.}~\bibnamefont {Kromin}}, \bibinfo {author} {\bibfnamefont
  {S.}~\bibnamefont {Jaiswal}}, \bibinfo {author} {\bibfnamefont
  {K.}~\bibnamefont {Litzius}}, \bibinfo {author} {\bibfnamefont
  {G.}~\bibnamefont {Jakob}}, \bibinfo {author} {\bibfnamefont
  {P.}~\bibnamefont {Virnau}}, \bibinfo {author} {\bibfnamefont
  {D.}~\bibnamefont {Pinna}}, \bibinfo {author} {\bibfnamefont
  {K.}~\bibnamefont {Everschor-Sitte}}, \bibinfo {author} {\bibfnamefont
  {L.}~\bibnamefont {R{\'o}zsa}}, \bibinfo {author} {\bibfnamefont
  {A.}~\bibnamefont {Donges}}, \bibinfo {author} {\bibfnamefont
  {U.}~\bibnamefont {Nowak}},\ and\ \bibinfo {author} {\bibfnamefont
  {M.}~\bibnamefont {Kl{\"a}ui}},\ }\bibfield  {title} {\bibinfo {title}
  {Thermal skyrmion diffusion used in a reshuffler device},\ }\href
  {https://doi.org/10.1038/s41565-019-0436-8} {\bibfield  {journal} {\bibinfo
  {journal} {Nature Nanotechnology}\ }\textbf {\bibinfo {volume} {14}},\
  \bibinfo {pages} {658} (\bibinfo {year} {2019})}\BibitemShut {NoStop}%
\bibitem [{\citenamefont {Mansell}\ \emph {et~al.}(2022)\citenamefont
  {Mansell}, \citenamefont {Zhou}, \citenamefont {Kohvakka}, \citenamefont
  {Ying}, \citenamefont {Elder}, \citenamefont {Granato}, \citenamefont
  {Ala-Nissila},\ and\ \citenamefont {van Dijken}}]{Mansell2022}%
  \BibitemOpen
  \bibfield  {author} {\bibinfo {author} {\bibfnamefont {R.}~\bibnamefont
  {Mansell}}, \bibinfo {author} {\bibfnamefont {Y.}~\bibnamefont {Zhou}},
  \bibinfo {author} {\bibfnamefont {K.}~\bibnamefont {Kohvakka}}, \bibinfo
  {author} {\bibfnamefont {S.-C.}\ \bibnamefont {Ying}}, \bibinfo {author}
  {\bibfnamefont {K.~R.}\ \bibnamefont {Elder}}, \bibinfo {author}
  {\bibfnamefont {E.}~\bibnamefont {Granato}}, \bibinfo {author} {\bibfnamefont
  {T.}~\bibnamefont {Ala-Nissila}},\ and\ \bibinfo {author} {\bibfnamefont
  {S.}~\bibnamefont {van Dijken}},\ }\bibfield  {title} {\bibinfo {title}
  {Weakly pinned skyrmion liquid in a magnetic heterostructure},\ }\href
  {https://doi.org/10.1103/PhysRevB.106.054413} {\bibfield  {journal} {\bibinfo
   {journal} {Phys. Rev. B}\ }\textbf {\bibinfo {volume} {106}},\ \bibinfo
  {pages} {054413} (\bibinfo {year} {2022})}\BibitemShut {NoStop}%
\bibitem [{\citenamefont {Huang}\ \emph {et~al.}(2020)\citenamefont {Huang},
  \citenamefont {Sch\"{o}nenberger}, \citenamefont {Cantoni}, \citenamefont
  {Heinen}, \citenamefont {Magrez}, \citenamefont {Rosch}, \citenamefont
  {Carbone},\ and\ \citenamefont {Rønnow}}]{Huang2020}%
  \BibitemOpen
  \bibfield  {author} {\bibinfo {author} {\bibfnamefont {P.}~\bibnamefont
  {Huang}}, \bibinfo {author} {\bibfnamefont {T.}~\bibnamefont
  {Sch\"{o}nenberger}}, \bibinfo {author} {\bibfnamefont {M.}~\bibnamefont
  {Cantoni}}, \bibinfo {author} {\bibfnamefont {L.}~\bibnamefont {Heinen}},
  \bibinfo {author} {\bibfnamefont {A.}~\bibnamefont {Magrez}}, \bibinfo
  {author} {\bibfnamefont {A.}~\bibnamefont {Rosch}}, \bibinfo {author}
  {\bibfnamefont {F.}~\bibnamefont {Carbone}},\ and\ \bibinfo {author}
  {\bibfnamefont {H.~M.}\ \bibnamefont {Rønnow}},\ }\bibfield  {title}
  {\bibinfo {title} {Melting of a skyrmion lattice to a skyrmion liquid via a
  hexatic phase},\ }\href {https://doi.org/10.1038/s41565-020-0716-3}
  {\bibfield  {journal} {\bibinfo  {journal} {Nat. Nanotechnol.}\ }\textbf
  {\bibinfo {volume} {15}},\ \bibinfo {pages} {761–767} (\bibinfo {year}
  {2020})}\BibitemShut {NoStop}%
\bibitem [{\citenamefont {Gruber}\ \emph {et~al.}(2025)\citenamefont {Gruber},
  \citenamefont {Roth{\"o}rl}, \citenamefont {Fr{\"o}hlich}, \citenamefont
  {Brems}, \citenamefont {Kammerbauer}, \citenamefont {Syskaki}, \citenamefont
  {Jefremovas}, \citenamefont {Krishnia}, \citenamefont {Sudb{\o}},
  \citenamefont {Virnau},\ and\ \citenamefont {Kl{\"a}ui}}]{Gruber2025}%
  \BibitemOpen
  \bibfield  {author} {\bibinfo {author} {\bibfnamefont {R.}~\bibnamefont
  {Gruber}}, \bibinfo {author} {\bibfnamefont {J.}~\bibnamefont {Roth{\"o}rl}},
  \bibinfo {author} {\bibfnamefont {S.~M.}\ \bibnamefont {Fr{\"o}hlich}},
  \bibinfo {author} {\bibfnamefont {M.~A.}\ \bibnamefont {Brems}}, \bibinfo
  {author} {\bibfnamefont {F.}~\bibnamefont {Kammerbauer}}, \bibinfo {author}
  {\bibfnamefont {M.-A.}\ \bibnamefont {Syskaki}}, \bibinfo {author}
  {\bibfnamefont {E.~M.}\ \bibnamefont {Jefremovas}}, \bibinfo {author}
  {\bibfnamefont {S.}~\bibnamefont {Krishnia}}, \bibinfo {author}
  {\bibfnamefont {A.}~\bibnamefont {Sudb{\o}}}, \bibinfo {author}
  {\bibfnamefont {P.}~\bibnamefont {Virnau}},\ and\ \bibinfo {author}
  {\bibfnamefont {M.}~\bibnamefont {Kl{\"a}ui}},\ }\bibfield  {title} {\bibinfo
  {title} {Real-time observation of topological defect dynamics mediating
  two-dimensional skyrmion lattice melting},\ }\href
  {https://doi.org/10.1038/s41565-025-01977-2} {\bibfield  {journal} {\bibinfo
  {journal} {Nature Nanotechnology}\ }\textbf {\bibinfo {volume} {20}},\
  \bibinfo {pages} {1405} (\bibinfo {year} {2025})}\BibitemShut {NoStop}%
\bibitem [{\citenamefont {Reichhardt}\ \emph {et~al.}(2015)\citenamefont
  {Reichhardt}, \citenamefont {Ray},\ and\ \citenamefont
  {Reichhardt}}]{Reichhardt2015}%
  \BibitemOpen
  \bibfield  {author} {\bibinfo {author} {\bibfnamefont {C.}~\bibnamefont
  {Reichhardt}}, \bibinfo {author} {\bibfnamefont {D.}~\bibnamefont {Ray}},\
  and\ \bibinfo {author} {\bibfnamefont {C.~J.~O.}\ \bibnamefont
  {Reichhardt}},\ }\bibfield  {title} {\bibinfo {title} {Collective transport
  properties of driven skyrmions with random disorder},\ }\href
  {https://doi.org/10.1103/PhysRevLett.114.217202} {\bibfield  {journal}
  {\bibinfo  {journal} {Phys. Rev. Lett.}\ }\textbf {\bibinfo {volume} {114}},\
  \bibinfo {pages} {217202} (\bibinfo {year} {2015})}\BibitemShut {NoStop}%
\bibitem [{\citenamefont {Silva}\ \emph {et~al.}(2014)\citenamefont {Silva},
  \citenamefont {Secchin}, \citenamefont {Moura-Melo}, \citenamefont
  {Pereira},\ and\ \citenamefont {Stamps}}]{Silva2014}%
  \BibitemOpen
  \bibfield  {author} {\bibinfo {author} {\bibfnamefont {R.~L.}\ \bibnamefont
  {Silva}}, \bibinfo {author} {\bibfnamefont {L.~D.}\ \bibnamefont {Secchin}},
  \bibinfo {author} {\bibfnamefont {W.~A.}\ \bibnamefont {Moura-Melo}},
  \bibinfo {author} {\bibfnamefont {A.~R.}\ \bibnamefont {Pereira}},\ and\
  \bibinfo {author} {\bibfnamefont {R.~L.}\ \bibnamefont {Stamps}},\ }\bibfield
   {title} {\bibinfo {title} {Emergence of skyrmion lattices and bimerons in
  chiral magnetic thin films with nonmagnetic impurities},\ }\href
  {https://doi.org/10.1103/PhysRevB.89.054434} {\bibfield  {journal} {\bibinfo
  {journal} {Phys. Rev. B}\ }\textbf {\bibinfo {volume} {89}},\ \bibinfo
  {pages} {054434} (\bibinfo {year} {2014})}\BibitemShut {NoStop}%
\bibitem [{\citenamefont {Chudnovsky}\ and\ \citenamefont
  {Garanin}(2018)}]{Chudnovsky2018}%
  \BibitemOpen
  \bibfield  {author} {\bibinfo {author} {\bibfnamefont {E.~M.}\ \bibnamefont
  {Chudnovsky}}\ and\ \bibinfo {author} {\bibfnamefont {D.~A.}\ \bibnamefont
  {Garanin}},\ }\bibfield  {title} {\bibinfo {title} {Skyrmion glass in a 2d
  heisenberg ferromagnet with quenched disorder},\ }\href
  {https://doi.org/10.1088/1367-2630/aab576} {\bibfield  {journal} {\bibinfo
  {journal} {New Journal of Physics}\ }\textbf {\bibinfo {volume} {20}},\
  \bibinfo {pages} {033006} (\bibinfo {year} {2018})}\BibitemShut {NoStop}%
\bibitem [{\citenamefont {Reichhardt}\ and\ \citenamefont
  {Reichhardt}(2019)}]{Reichhardt2019}%
  \BibitemOpen
  \bibfield  {author} {\bibinfo {author} {\bibfnamefont {C.}~\bibnamefont
  {Reichhardt}}\ and\ \bibinfo {author} {\bibfnamefont {C.~J.~O.}\ \bibnamefont
  {Reichhardt}},\ }\bibfield  {title} {\bibinfo {title} {Nonlinear transport,
  dynamic ordering, and clustering for driven skyrmions on random pinning},\
  }\href {https://doi.org/10.1103/PhysRevB.99.104418} {\bibfield  {journal}
  {\bibinfo  {journal} {Phys. Rev. B}\ }\textbf {\bibinfo {volume} {99}},\
  \bibinfo {pages} {104418} (\bibinfo {year} {2019})}\BibitemShut {NoStop}%
\bibitem [{\citenamefont {Rajeswari}\ \emph {et~al.}(2015)\citenamefont
  {Rajeswari}, \citenamefont {Huang}, \citenamefont {Mancini}, \citenamefont
  {Murooka}, \citenamefont {Latychevskaia}, \citenamefont {McGrouther},
  \citenamefont {Cantoni}, \citenamefont {Baldini}, \citenamefont {White},
  \citenamefont {Magrez}, \citenamefont {Giamarchi}, \citenamefont {Rønnow},\
  and\ \citenamefont {Carbone}}]{Rajeswari2015}%
  \BibitemOpen
  \bibfield  {author} {\bibinfo {author} {\bibfnamefont {J.}~\bibnamefont
  {Rajeswari}}, \bibinfo {author} {\bibfnamefont {P.}~\bibnamefont {Huang}},
  \bibinfo {author} {\bibfnamefont {G.~F.}\ \bibnamefont {Mancini}}, \bibinfo
  {author} {\bibfnamefont {Y.}~\bibnamefont {Murooka}}, \bibinfo {author}
  {\bibfnamefont {T.}~\bibnamefont {Latychevskaia}}, \bibinfo {author}
  {\bibfnamefont {D.}~\bibnamefont {McGrouther}}, \bibinfo {author}
  {\bibfnamefont {M.}~\bibnamefont {Cantoni}}, \bibinfo {author} {\bibfnamefont
  {E.}~\bibnamefont {Baldini}}, \bibinfo {author} {\bibfnamefont {J.~S.}\
  \bibnamefont {White}}, \bibinfo {author} {\bibfnamefont {A.}~\bibnamefont
  {Magrez}}, \bibinfo {author} {\bibfnamefont {T.}~\bibnamefont {Giamarchi}},
  \bibinfo {author} {\bibfnamefont {H.~M.}\ \bibnamefont {Rønnow}},\ and\
  \bibinfo {author} {\bibfnamefont {F.}~\bibnamefont {Carbone}},\ }\bibfield
  {title} {\bibinfo {title} {Filming the formation and fluctuation of skyrmion
  domains by cryo-lorentz transmission electron microscopy},\ }\href
  {https://doi.org/10.1073/pnas.1513343112} {\bibfield  {journal} {\bibinfo
  {journal} {Proceedings of the National Academy of Sciences}\ }\textbf
  {\bibinfo {volume} {112}},\ \bibinfo {pages} {14212–14217} (\bibinfo {year}
  {2015})}\BibitemShut {NoStop}%
\bibitem [{\citenamefont {Su}\ \emph {et~al.}(2026)\citenamefont {Su},
  \citenamefont {Ma}, \citenamefont {Cheng},\ and\ \citenamefont
  {Luo}}]{Su2026}%
  \BibitemOpen
  \bibfield  {author} {\bibinfo {author} {\bibfnamefont {W.-Y.}\ \bibnamefont
  {Su}}, \bibinfo {author} {\bibfnamefont {N.}~\bibnamefont {Ma}}, \bibinfo
  {author} {\bibfnamefont {C.}~\bibnamefont {Cheng}},\ and\ \bibinfo {author}
  {\bibfnamefont {H.-G.}\ \bibnamefont {Luo}},\ }\bibfield  {title} {\bibinfo
  {title} {Field-selected topological buffering in a disordered skyrmion
  crystal},\ }\href {https://doi.org/10.48550/arXiv.2607.28458} {\bibfield
  {journal} {\bibinfo  {journal} {arXiv:2607.28458}\ } (\bibinfo {year}
  {2026})}\BibitemShut {NoStop}%
\bibitem [{\citenamefont {Wang}\ \emph {et~al.}(2020)\citenamefont {Wang},
  \citenamefont {Brataas},\ and\ \citenamefont {Troncoso}}]{WangPRL2020}%
  \BibitemOpen
  \bibfield  {author} {\bibinfo {author} {\bibfnamefont {X.~S.}\ \bibnamefont
  {Wang}}, \bibinfo {author} {\bibfnamefont {A.}~\bibnamefont {Brataas}},\ and\
  \bibinfo {author} {\bibfnamefont {R.~E.}\ \bibnamefont {Troncoso}},\
  }\bibfield  {title} {\bibinfo {title} {Bosonic bott index and
  disorder-induced topological transitions of magnons},\ }\href
  {https://doi.org/10.1103/PhysRevLett.125.217202} {\bibfield  {journal}
  {\bibinfo  {journal} {Phys. Rev. Lett.}\ }\textbf {\bibinfo {volume} {125}},\
  \bibinfo {pages} {217202} (\bibinfo {year} {2020})}\BibitemShut {NoStop}%
\bibitem [{\citenamefont {Rosales}\ and\ \citenamefont
  {Troncoso}(2024)}]{Rosales2024}%
  \BibitemOpen
  \bibfield  {author} {\bibinfo {author} {\bibfnamefont {H.~D.}\ \bibnamefont
  {Rosales}}\ and\ \bibinfo {author} {\bibfnamefont {R.~E.}\ \bibnamefont
  {Troncoso}},\ }\bibfield  {title} {\bibinfo {title} {Robustness of
  topological magnons in disordered arrays of skyrmions},\ }\href
  {https://doi.org/10.1103/PhysRevB.110.134435} {\bibfield  {journal} {\bibinfo
   {journal} {Phys. Rev. B}\ }\textbf {\bibinfo {volume} {110}},\ \bibinfo
  {pages} {134435} (\bibinfo {year} {2024})}\BibitemShut {NoStop}%
\bibitem [{\citenamefont {Iwasaki}\ \emph {et~al.}(2014)\citenamefont
  {Iwasaki}, \citenamefont {Beekman},\ and\ \citenamefont
  {Nagaosa}}]{Iwasaki2014}%
  \BibitemOpen
  \bibfield  {author} {\bibinfo {author} {\bibfnamefont {J.}~\bibnamefont
  {Iwasaki}}, \bibinfo {author} {\bibfnamefont {A.~J.}\ \bibnamefont
  {Beekman}},\ and\ \bibinfo {author} {\bibfnamefont {N.}~\bibnamefont
  {Nagaosa}},\ }\bibfield  {title} {\bibinfo {title} {Theory of magnon-skyrmion
  scattering in chiral magnets},\ }\href
  {https://doi.org/10.1103/PhysRevB.89.064412} {\bibfield  {journal} {\bibinfo
  {journal} {Phys. Rev. B}\ }\textbf {\bibinfo {volume} {89}},\ \bibinfo
  {pages} {064412} (\bibinfo {year} {2014})}\BibitemShut {NoStop}%
\bibitem [{\citenamefont {Chatzichrysafis}\ and\ \citenamefont
  {Mook}(2025)}]{Chatzichrysafis2025}%
  \BibitemOpen
  \bibfield  {author} {\bibinfo {author} {\bibfnamefont {D.}~\bibnamefont
  {Chatzichrysafis}}\ and\ \bibinfo {author} {\bibfnamefont {A.}~\bibnamefont
  {Mook}},\ }\bibfield  {title} {\bibinfo {title} {Thermal hall effect of
  magnons from many-body skew scattering},\ }\href
  {https://doi.org/10.1103/PhysRevB.111.134405} {\bibfield  {journal} {\bibinfo
   {journal} {Phys. Rev. B}\ }\textbf {\bibinfo {volume} {111}},\ \bibinfo
  {pages} {134405} (\bibinfo {year} {2025})}\BibitemShut {NoStop}%
\bibitem [{\citenamefont {Wei{\ss{}}e}\ \emph {et~al.}(2006)\citenamefont
  {Wei{\ss{}}e}, \citenamefont {Wellein}, \citenamefont {Alvermann},\ and\
  \citenamefont {Fehske}}]{KPM-RMP2006}%
  \BibitemOpen
  \bibfield  {author} {\bibinfo {author} {\bibfnamefont {A.}~\bibnamefont
  {Wei{\ss{}}e}}, \bibinfo {author} {\bibfnamefont {G.}~\bibnamefont
  {Wellein}}, \bibinfo {author} {\bibfnamefont {A.}~\bibnamefont {Alvermann}},\
  and\ \bibinfo {author} {\bibfnamefont {H.}~\bibnamefont {Fehske}},\
  }\bibfield  {title} {\bibinfo {title} {The kernel polynomial method},\ }\href
  {https://doi.org/10.1103/RevModPhys.78.275} {\bibfield  {journal} {\bibinfo
  {journal} {Rev. Mod. Phys.}\ }\textbf {\bibinfo {volume} {78}},\ \bibinfo
  {pages} {275} (\bibinfo {year} {2006})}\BibitemShut {NoStop}%
\bibitem [{SM()}]{SM}%
  \BibitemOpen
  \href@noop {} {}\bibinfo {note} {See Supplemental Material at [URL will be
  inserted by publisher] for texture preparation, structural observables, the
  spin-wave and kernel-polynomial formalism, the reciprocal-space calculation
  of the clean crystal, statistical diagnostics and the range of validity of
  static textures}\BibitemShut {NoStop}%
\bibitem [{\citenamefont {Berg}\ and\ \citenamefont
  {L{\"u}scher}(1981)}]{BergLuscher1981}%
  \BibitemOpen
  \bibfield  {author} {\bibinfo {author} {\bibfnamefont {B.}~\bibnamefont
  {Berg}}\ and\ \bibinfo {author} {\bibfnamefont {M.}~\bibnamefont
  {L{\"u}scher}},\ }\bibfield  {title} {\bibinfo {title} {Definition and
  statistical distributions of a topological number in the lattice {O(3)}
  $\sigma$-model},\ }\href {https://doi.org/10.1016/0550-3213(81)90568-X}
  {\bibfield  {journal} {\bibinfo  {journal} {Nucl. Phys. B}\ }\textbf
  {\bibinfo {volume} {190}},\ \bibinfo {pages} {412} (\bibinfo {year}
  {1981})}\BibitemShut {NoStop}%
\bibitem [{\citenamefont {Nishikawa}\ \emph {et~al.}(2019)\citenamefont
  {Nishikawa}, \citenamefont {Hukushima},\ and\ \citenamefont
  {Krauth}}]{Nishikawa2019}%
  \BibitemOpen
  \bibfield  {author} {\bibinfo {author} {\bibfnamefont {Y.}~\bibnamefont
  {Nishikawa}}, \bibinfo {author} {\bibfnamefont {K.}~\bibnamefont
  {Hukushima}},\ and\ \bibinfo {author} {\bibfnamefont {W.}~\bibnamefont
  {Krauth}},\ }\bibfield  {title} {\bibinfo {title} {Solid-liquid transition of
  skyrmions in a two-dimensional chiral magnet},\ }\href
  {https://doi.org/10.1103/PhysRevB.99.064435} {\bibfield  {journal} {\bibinfo
  {journal} {Phys. Rev. B}\ }\textbf {\bibinfo {volume} {99}},\ \bibinfo
  {pages} {064435} (\bibinfo {year} {2019})}\BibitemShut {NoStop}%
\bibitem [{\citenamefont {Holstein}\ and\ \citenamefont
  {Primakoff}(1940)}]{HolsteinPR1940}%
  \BibitemOpen
  \bibfield  {author} {\bibinfo {author} {\bibfnamefont {T.}~\bibnamefont
  {Holstein}}\ and\ \bibinfo {author} {\bibfnamefont {H.}~\bibnamefont
  {Primakoff}},\ }\bibfield  {title} {\bibinfo {title} {Field dependence of the
  intrinsic domain magnetization of a ferromagnet},\ }\href
  {https://doi.org/10.1103/PhysRev.58.1098} {\bibfield  {journal} {\bibinfo
  {journal} {Phys. Rev.}\ }\textbf {\bibinfo {volume} {58}},\ \bibinfo {pages}
  {1098} (\bibinfo {year} {1940})}\BibitemShut {NoStop}%
\bibitem [{\citenamefont {Colpa}(1978)}]{colpa1978}%
  \BibitemOpen
  \bibfield  {author} {\bibinfo {author} {\bibfnamefont {J.}~\bibnamefont
  {Colpa}},\ }\bibfield  {title} {\bibinfo {title} {Diagonalization of the
  quadratic boson hamiltonian},\ }\href
  {https://doi.org/10.1016/0378-4371(78)90160-7} {\bibfield  {journal}
  {\bibinfo  {journal} {Physica A: Statistical Mechanics and its Applications}\
  }\textbf {\bibinfo {volume} {93}},\ \bibinfo {pages} {327} (\bibinfo {year}
  {1978})}\BibitemShut {NoStop}%
\bibitem [{\citenamefont {Qin}\ \emph {et~al.}(2011)\citenamefont {Qin},
  \citenamefont {Niu},\ and\ \citenamefont {Shi}}]{Qin2011}%
  \BibitemOpen
  \bibfield  {author} {\bibinfo {author} {\bibfnamefont {T.}~\bibnamefont
  {Qin}}, \bibinfo {author} {\bibfnamefont {Q.}~\bibnamefont {Niu}},\ and\
  \bibinfo {author} {\bibfnamefont {J.}~\bibnamefont {Shi}},\ }\bibfield
  {title} {\bibinfo {title} {Energy magnetization and the thermal hall
  effect},\ }\href {https://doi.org/10.1103/PhysRevLett.107.236601} {\bibfield
  {journal} {\bibinfo  {journal} {Phys. Rev. Lett.}\ }\textbf {\bibinfo
  {volume} {107}},\ \bibinfo {pages} {236601} (\bibinfo {year}
  {2011})}\BibitemShut {NoStop}%
\bibitem [{\citenamefont {Zhang}\ and\ \citenamefont
  {Xu}(2024)}]{Zhang2024-KPM}%
  \BibitemOpen
  \bibfield  {author} {\bibinfo {author} {\bibfnamefont {N.}~\bibnamefont
  {Zhang}}\ and\ \bibinfo {author} {\bibfnamefont {H.}~\bibnamefont {Xu}},\
  }\bibfield  {title} {\bibinfo {title} {Real-space calculation of thermal hall
  effects in strained and disordered kagome ferromagnets},\ }\href
  {https://doi.org/10.1088/1361-6463/ad60da} {\bibfield  {journal} {\bibinfo
  {journal} {Journal of Physics D: Applied Physics}\ }\textbf {\bibinfo
  {volume} {57}},\ \bibinfo {pages} {405003} (\bibinfo {year}
  {2024})}\BibitemShut {NoStop}%
\bibitem [{\citenamefont {Lane}\ \emph {et~al.}(2024)\citenamefont {Lane},
  \citenamefont {Zhang}, \citenamefont {Dahlbom}, \citenamefont {Quinn},
  \citenamefont {Somma}, \citenamefont {Mourigal}, \citenamefont {Batista},\
  and\ \citenamefont {Barros}}]{Lane2024}%
  \BibitemOpen
  \bibfield  {author} {\bibinfo {author} {\bibfnamefont {H.}~\bibnamefont
  {Lane}}, \bibinfo {author} {\bibfnamefont {H.}~\bibnamefont {Zhang}},
  \bibinfo {author} {\bibfnamefont {D.}~\bibnamefont {Dahlbom}}, \bibinfo
  {author} {\bibfnamefont {S.}~\bibnamefont {Quinn}}, \bibinfo {author}
  {\bibfnamefont {R.}~\bibnamefont {Somma}}, \bibinfo {author} {\bibfnamefont
  {M.}~\bibnamefont {Mourigal}}, \bibinfo {author} {\bibfnamefont {C.~D.}\
  \bibnamefont {Batista}},\ and\ \bibinfo {author} {\bibfnamefont
  {K.}~\bibnamefont {Barros}},\ }\bibfield  {title} {\bibinfo {title} {Kernel
  polynomial method for linear spin wave theory},\ }\href
  {https://doi.org/10.21468/SciPostPhys.17.5.145} {\bibfield  {journal}
  {\bibinfo  {journal} {SciPost Phys.}\ }\textbf {\bibinfo {volume} {17}},\
  \bibinfo {pages} {145} (\bibinfo {year} {2024})}\BibitemShut {NoStop}%
\bibitem [{\citenamefont {Xu}(2025)}]{Xu2025-KPM}%
  \BibitemOpen
  \bibfield  {author} {\bibinfo {author} {\bibfnamefont {H.}~\bibnamefont
  {Xu}},\ }\bibfield  {title} {\bibinfo {title} {Real-space
  chebyshev-bogoliubov method for topological thermal transport in magnon
  systems},\ }\href {https://doi.org/10.1103/8l5b-fypr} {\bibfield  {journal}
  {\bibinfo  {journal} {Physical Review B}\ }\textbf {\bibinfo {volume}
  {112}},\ \bibinfo {pages} {104404} (\bibinfo {year} {2025})}\BibitemShut
  {NoStop}%
\bibitem [{\citenamefont {Raju}\ \emph {et~al.}(2021)\citenamefont {Raju},
  \citenamefont {Petrović}, \citenamefont {Yagil}, \citenamefont {Denisov},
  \citenamefont {Duong}, \citenamefont {G\"{o}bel}, \citenamefont
  {Şaşıoğlu}, \citenamefont {Auslaender}, \citenamefont {Mertig},
  \citenamefont {Rozhansky},\ and\ \citenamefont {Panagopoulos}}]{Raju2021}%
  \BibitemOpen
  \bibfield  {author} {\bibinfo {author} {\bibfnamefont {M.}~\bibnamefont
  {Raju}}, \bibinfo {author} {\bibfnamefont {A.~P.}\ \bibnamefont {Petrović}},
  \bibinfo {author} {\bibfnamefont {A.}~\bibnamefont {Yagil}}, \bibinfo
  {author} {\bibfnamefont {K.~S.}\ \bibnamefont {Denisov}}, \bibinfo {author}
  {\bibfnamefont {N.~K.}\ \bibnamefont {Duong}}, \bibinfo {author}
  {\bibfnamefont {B.}~\bibnamefont {G\"{o}bel}}, \bibinfo {author}
  {\bibfnamefont {E.}~\bibnamefont {Şaşıoğlu}}, \bibinfo {author}
  {\bibfnamefont {O.~M.}\ \bibnamefont {Auslaender}}, \bibinfo {author}
  {\bibfnamefont {I.}~\bibnamefont {Mertig}}, \bibinfo {author} {\bibfnamefont
  {I.~V.}\ \bibnamefont {Rozhansky}},\ and\ \bibinfo {author} {\bibfnamefont
  {C.}~\bibnamefont {Panagopoulos}},\ }\bibfield  {title} {\bibinfo {title}
  {Colossal topological hall effect at the transition between isolated and
  lattice-phase interfacial skyrmions},\ }\bibfield  {journal} {\bibinfo
  {journal} {Nature Communications}\ }\textbf {\bibinfo {volume} {12}},\ \href
  {https://doi.org/10.1038/s41467-021-22976-6} {10.1038/s41467-021-22976-6}
  (\bibinfo {year} {2021})\BibitemShut {NoStop}%
\bibitem [{\citenamefont {Neumann}\ \emph {et~al.}(2022)\citenamefont
  {Neumann}, \citenamefont {Mook}, \citenamefont {Henk},\ and\ \citenamefont
  {Mertig}}]{Neumann2022}%
  \BibitemOpen
  \bibfield  {author} {\bibinfo {author} {\bibfnamefont {R.~R.}\ \bibnamefont
  {Neumann}}, \bibinfo {author} {\bibfnamefont {A.}~\bibnamefont {Mook}},
  \bibinfo {author} {\bibfnamefont {J.}~\bibnamefont {Henk}},\ and\ \bibinfo
  {author} {\bibfnamefont {I.}~\bibnamefont {Mertig}},\ }\bibfield  {title}
  {\bibinfo {title} {Thermal {H}all effect of magnons in collinear
  antiferromagnetic insulators: Signatures of magnetic and topological phase
  transitions},\ }\href {https://doi.org/10.1103/PhysRevLett.128.117201}
  {\bibfield  {journal} {\bibinfo  {journal} {Phys. Rev. Lett.}\ }\textbf
  {\bibinfo {volume} {128}},\ \bibinfo {pages} {117201} (\bibinfo {year}
  {2022})}\BibitemShut {NoStop}%
\bibitem [{\citenamefont {Mangeolle}\ and\ \citenamefont
  {Knolle}(2026)}]{Mangeolle2025}%
  \BibitemOpen
  \bibfield  {author} {\bibinfo {author} {\bibfnamefont {L.}~\bibnamefont
  {Mangeolle}}\ and\ \bibinfo {author} {\bibfnamefont {J.}~\bibnamefont
  {Knolle}},\ }\bibfield  {title} {\bibinfo {title} {Extrinsic contribution to
  bosonic thermal hall transport},\ }\href {https://doi.org/10.1103/grzx-v6sj}
  {\bibfield  {journal} {\bibinfo  {journal} {Phys. Rev. X}\ }\textbf {\bibinfo
  {volume} {16}},\ \bibinfo {pages} {011048} (\bibinfo {year}
  {2026})}\BibitemShut {NoStop}%
\bibitem [{\citenamefont {Rosales}\ \emph {et~al.}(2015)\citenamefont
  {Rosales}, \citenamefont {Cabra},\ and\ \citenamefont
  {Pujol}}]{rosales2015three}%
  \BibitemOpen
  \bibfield  {author} {\bibinfo {author} {\bibfnamefont {H.~D.}\ \bibnamefont
  {Rosales}}, \bibinfo {author} {\bibfnamefont {D.~C.}\ \bibnamefont {Cabra}},\
  and\ \bibinfo {author} {\bibfnamefont {P.}~\bibnamefont {Pujol}},\ }\bibfield
   {title} {\bibinfo {title} {Three-sublattice skyrmion crystal in the
  antiferromagnetic triangular lattice},\ }\href
  {https://doi.org/https://doi.org/10.1103/PhysRevB.92.214439} {\bibfield
  {journal} {\bibinfo  {journal} {Phys. Rev. B}\ }\textbf {\bibinfo {volume}
  {92}},\ \bibinfo {pages} {214439} (\bibinfo {year} {2015})}\BibitemShut
  {NoStop}%
\bibitem [{\citenamefont {Gao}\ \emph {et~al.}(2020)\citenamefont {Gao},
  \citenamefont {Rosales}, \citenamefont {Gómez~Albarracín}, \citenamefont
  {Tsurkan}, \citenamefont {Kaur}, \citenamefont {Fennell}, \citenamefont
  {Steffens}, \citenamefont {Boehm}, \citenamefont {Čermák}, \citenamefont
  {Schneidewind}, \citenamefont {Ressouche}, \citenamefont {Cabra},
  \citenamefont {R\"{u}egg},\ and\ \citenamefont
  {Zaharko}}]{gao2020fractional}%
  \BibitemOpen
  \bibfield  {author} {\bibinfo {author} {\bibfnamefont {S.}~\bibnamefont
  {Gao}}, \bibinfo {author} {\bibfnamefont {H.~D.}\ \bibnamefont {Rosales}},
  \bibinfo {author} {\bibfnamefont {F.~A.}\ \bibnamefont {Gómez~Albarracín}},
  \bibinfo {author} {\bibfnamefont {V.}~\bibnamefont {Tsurkan}}, \bibinfo
  {author} {\bibfnamefont {G.}~\bibnamefont {Kaur}}, \bibinfo {author}
  {\bibfnamefont {T.}~\bibnamefont {Fennell}}, \bibinfo {author} {\bibfnamefont
  {P.}~\bibnamefont {Steffens}}, \bibinfo {author} {\bibfnamefont
  {M.}~\bibnamefont {Boehm}}, \bibinfo {author} {\bibfnamefont
  {P.}~\bibnamefont {Čermák}}, \bibinfo {author} {\bibfnamefont
  {A.}~\bibnamefont {Schneidewind}}, \bibinfo {author} {\bibfnamefont
  {E.}~\bibnamefont {Ressouche}}, \bibinfo {author} {\bibfnamefont {D.~C.}\
  \bibnamefont {Cabra}}, \bibinfo {author} {\bibfnamefont {C.}~\bibnamefont
  {R\"{u}egg}},\ and\ \bibinfo {author} {\bibfnamefont {O.}~\bibnamefont
  {Zaharko}},\ }\bibfield  {title} {\bibinfo {title} {Fractional
  antiferromagnetic skyrmion lattice induced by anisotropic couplings},\ }\href
  {https://doi.org/10.1038/s41586-020-2716-8} {\bibfield  {journal} {\bibinfo
  {journal} {Nature}\ }\textbf {\bibinfo {volume} {586}},\ \bibinfo {pages}
  {37–41} (\bibinfo {year} {2020})}\BibitemShut {NoStop}%
\bibitem [{\citenamefont {Rosales}\ \emph {et~al.}(2022)\citenamefont
  {Rosales}, \citenamefont {G{\'o}mez~Albarrac{\'i}n}, \citenamefont
  {Guratinder}, \citenamefont {Tsurkan}, \citenamefont {Prodan}, \citenamefont
  {Ressouche},\ and\ \citenamefont {Zaharko}}]{Rosales2022}%
  \BibitemOpen
  \bibfield  {author} {\bibinfo {author} {\bibfnamefont {H.~D.}\ \bibnamefont
  {Rosales}}, \bibinfo {author} {\bibfnamefont {F.~A.}\ \bibnamefont
  {G{\'o}mez~Albarrac{\'i}n}}, \bibinfo {author} {\bibfnamefont
  {K.}~\bibnamefont {Guratinder}}, \bibinfo {author} {\bibfnamefont
  {V.}~\bibnamefont {Tsurkan}}, \bibinfo {author} {\bibfnamefont
  {L.}~\bibnamefont {Prodan}}, \bibinfo {author} {\bibfnamefont
  {E.}~\bibnamefont {Ressouche}},\ and\ \bibinfo {author} {\bibfnamefont
  {O.}~\bibnamefont {Zaharko}},\ }\bibfield  {title} {\bibinfo {title}
  {Anisotropy-driven response of the fractional antiferromagnetic skyrmion
  lattice in mnsc2s4 to applied magnetic fields},\ }\href
  {https://doi.org/10.1103/PhysRevB.105.224402} {\bibfield  {journal} {\bibinfo
   {journal} {Phys. Rev. B}\ }\textbf {\bibinfo {volume} {105}},\ \bibinfo
  {pages} {224402} (\bibinfo {year} {2022})}\BibitemShut {NoStop}%
\bibitem [{\citenamefont {Mohylna}\ \emph {et~al.}(2022)\citenamefont
  {Mohylna}, \citenamefont {G{\'o}mez~Albarrac{\'\i}n}, \citenamefont
  {{\v{Z}}ukovi{\v{c}}},\ and\ \citenamefont
  {Rosales}}]{mohylna2022spontaneous}%
  \BibitemOpen
  \bibfield  {author} {\bibinfo {author} {\bibfnamefont {M.}~\bibnamefont
  {Mohylna}}, \bibinfo {author} {\bibfnamefont {F.~A.}\ \bibnamefont
  {G{\'o}mez~Albarrac{\'\i}n}}, \bibinfo {author} {\bibfnamefont
  {M.}~\bibnamefont {{\v{Z}}ukovi{\v{c}}}},\ and\ \bibinfo {author}
  {\bibfnamefont {H.~D.}\ \bibnamefont {Rosales}},\ }\bibfield  {title}
  {\bibinfo {title} {Spontaneous antiferromagnetic skyrmion/antiskyrmion
  lattice and spiral spin-liquid states in the frustrated triangular lattice},\
  }\href {https://doi.org/https://doi.org/10.1103/PhysRevB.106.224406}
  {\bibfield  {journal} {\bibinfo  {journal} {Phys. Rev. B}\ }\textbf {\bibinfo
  {volume} {106}},\ \bibinfo {pages} {224406} (\bibinfo {year}
  {2022})}\BibitemShut {NoStop}%
\end{thebibliography}

\begin{thebibliography}{15}%
\makeatletter
\providecommand \@ifxundefined [1]{%
 \@ifx{#1\undefined}
}%
\providecommand \@ifnum [1]{%
 \ifnum #1\expandafter \@firstoftwo
 \else \expandafter \@secondoftwo
 \fi
}%
\providecommand \@ifx [1]{%
 \ifx #1\expandafter \@firstoftwo
 \else \expandafter \@secondoftwo
 \fi
}%
\providecommand \natexlab [1]{#1}%
\providecommand \enquote  [1]{``#1''}%
\providecommand \bibnamefont  [1]{#1}%
\providecommand \bibfnamefont [1]{#1}%
\providecommand \citenamefont [1]{#1}%
\providecommand \href@noop [0]{\@secondoftwo}%
\providecommand \href [0]{\begingroup \@sanitize@url \@href}%
\providecommand \@href[1]{\@@startlink{#1}\@@href}%
\providecommand \@@href[1]{\endgroup#1\@@endlink}%
\providecommand \@sanitize@url [0]{\catcode `\\12\catcode `\$12\catcode
  `\&12\catcode `\#12\catcode `\^12\catcode `\_12\catcode `\%12\relax}%
\providecommand \@@startlink[1]{}%
\providecommand \@@endlink[0]{}%
\providecommand \url  [0]{\begingroup\@sanitize@url \@url }%
\providecommand \@url [1]{\endgroup\@href {#1}{\urlprefix }}%
\providecommand \urlprefix  [0]{URL }%
\providecommand \Eprint [0]{\href }%
\providecommand \doibase [0]{https://doi.org/}%
\providecommand \selectlanguage [0]{\@gobble}%
\providecommand \bibinfo  [0]{\@secondoftwo}%
\providecommand \bibfield  [0]{\@secondoftwo}%
\providecommand \translation [1]{[#1]}%
\providecommand \BibitemOpen [0]{}%
\providecommand \bibitemStop [0]{}%
\providecommand \bibitemNoStop [0]{.\EOS\space}%
\providecommand \EOS [0]{\spacefactor3000\relax}%
\providecommand \BibitemShut  [1]{\csname bibitem#1\endcsname}%
\let\auto@bib@innerbib\@empty
\bibitem [{\citenamefont {Berg}\ and\ \citenamefont
  {L{\"u}scher}(1981)}]{SM-BergLuscher1981}%
  \BibitemOpen
  \bibfield  {author} {\bibinfo {author} {\bibfnamefont {B.}~\bibnamefont
  {Berg}}\ and\ \bibinfo {author} {\bibfnamefont {M.}~\bibnamefont
  {L{\"u}scher}},\ }\bibfield  {title} {\bibinfo {title} {Definition and
  statistical distributions of a topological number in the lattice {O(3)}
  $\sigma$-model},\ }\href {https://doi.org/10.1016/0550-3213(81)90568-X}
  {\bibfield  {journal} {\bibinfo  {journal} {Nucl. Phys. B}\ }\textbf
  {\bibinfo {volume} {190}},\ \bibinfo {pages} {412} (\bibinfo {year}
  {1981})}\BibitemShut {NoStop}%
\bibitem [{\citenamefont {Nishikawa}\ \emph {et~al.}(2019)\citenamefont
  {Nishikawa}, \citenamefont {Hukushima},\ and\ \citenamefont
  {Krauth}}]{SM-Nishikawa2019}%
  \BibitemOpen
  \bibfield  {author} {\bibinfo {author} {\bibfnamefont {Y.}~\bibnamefont
  {Nishikawa}}, \bibinfo {author} {\bibfnamefont {K.}~\bibnamefont
  {Hukushima}},\ and\ \bibinfo {author} {\bibfnamefont {W.}~\bibnamefont
  {Krauth}},\ }\bibfield  {title} {\bibinfo {title} {Solid-liquid transition of
  skyrmions in a two-dimensional chiral magnet},\ }\href
  {https://doi.org/10.1103/PhysRevB.99.064435} {\bibfield  {journal} {\bibinfo
  {journal} {Phys. Rev. B}\ }\textbf {\bibinfo {volume} {99}},\ \bibinfo
  {pages} {064435} (\bibinfo {year} {2019})}\BibitemShut {NoStop}%
\bibitem [{\citenamefont {Su}\ \emph {et~al.}(2026)\citenamefont {Su},
  \citenamefont {Ma}, \citenamefont {Cheng},\ and\ \citenamefont
  {Luo}}]{SM-Su2026}%
  \BibitemOpen
  \bibfield  {author} {\bibinfo {author} {\bibfnamefont {W.-Y.}\ \bibnamefont
  {Su}}, \bibinfo {author} {\bibfnamefont {N.}~\bibnamefont {Ma}}, \bibinfo
  {author} {\bibfnamefont {C.}~\bibnamefont {Cheng}},\ and\ \bibinfo {author}
  {\bibfnamefont {H.-G.}\ \bibnamefont {Luo}},\ }\bibfield  {title} {\bibinfo
  {title} {Field-selected topological buffering in a disordered skyrmion
  crystal},\ }\href {https://doi.org/10.48550/arXiv.2607.28458} {\bibfield
  {journal} {\bibinfo  {journal} {arXiv:2607.28458}\ } (\bibinfo {year}
  {2026})}\BibitemShut {NoStop}%
\bibitem [{\citenamefont {Holstein}\ and\ \citenamefont
  {Primakoff}(1940)}]{SM-HolsteinPR1940}%
  \BibitemOpen
  \bibfield  {author} {\bibinfo {author} {\bibfnamefont {T.}~\bibnamefont
  {Holstein}}\ and\ \bibinfo {author} {\bibfnamefont {H.}~\bibnamefont
  {Primakoff}},\ }\bibfield  {title} {\bibinfo {title} {Field dependence of the
  intrinsic domain magnetization of a ferromagnet},\ }\href
  {https://doi.org/10.1103/PhysRev.58.1098} {\bibfield  {journal} {\bibinfo
  {journal} {Phys. Rev.}\ }\textbf {\bibinfo {volume} {58}},\ \bibinfo {pages}
  {1098} (\bibinfo {year} {1940})}\BibitemShut {NoStop}%
\bibitem [{\citenamefont {Colpa}(1978)}]{SM-colpa1978}%
  \BibitemOpen
  \bibfield  {author} {\bibinfo {author} {\bibfnamefont {J.}~\bibnamefont
  {Colpa}},\ }\bibfield  {title} {\bibinfo {title} {Diagonalization of the
  quadratic boson hamiltonian},\ }\href
  {https://doi.org/10.1016/0378-4371(78)90160-7} {\bibfield  {journal}
  {\bibinfo  {journal} {Physica A: Statistical Mechanics and its Applications}\
  }\textbf {\bibinfo {volume} {93}},\ \bibinfo {pages} {327} (\bibinfo {year}
  {1978})}\BibitemShut {NoStop}%
\bibitem [{\citenamefont {Matsumoto}\ and\ \citenamefont
  {Murakami}(2011)}]{SM-Matsumoto2011b}%
  \BibitemOpen
  \bibfield  {author} {\bibinfo {author} {\bibfnamefont {R.}~\bibnamefont
  {Matsumoto}}\ and\ \bibinfo {author} {\bibfnamefont {S.}~\bibnamefont
  {Murakami}},\ }\bibfield  {title} {\bibinfo {title} {{Rotational motion of
  magnons and the thermal Hall effect}},\ }\href
  {https://doi.org/10.1103/PhysRevB.84.184406} {\bibfield  {journal} {\bibinfo
  {journal} {Physical Review B}\ }\textbf {\bibinfo {volume} {84}},\ \bibinfo
  {pages} {184406} (\bibinfo {year} {2011})}\BibitemShut {NoStop}%
\bibitem [{\citenamefont {Zhang}\ \emph {et~al.}(2024)\citenamefont {Zhang},
  \citenamefont {Gao},\ and\ \citenamefont {Chen}}]{SM-Zhang2024}%
  \BibitemOpen
  \bibfield  {author} {\bibinfo {author} {\bibfnamefont {X.-T.}\ \bibnamefont
  {Zhang}}, \bibinfo {author} {\bibfnamefont {Y.~H.}\ \bibnamefont {Gao}},\
  and\ \bibinfo {author} {\bibfnamefont {G.}~\bibnamefont {Chen}},\ }\bibfield
  {title} {\bibinfo {title} {Thermal hall effects in quantum magnets},\ }\href
  {https://doi.org/10.1016/j.physrep.2024.03.004} {\bibfield  {journal}
  {\bibinfo  {journal} {Physics Reports}\ }\textbf {\bibinfo {volume} {1070}},\
  \bibinfo {pages} {1–59} (\bibinfo {year} {2024})}\BibitemShut {NoStop}%
\bibitem [{\citenamefont {Mook}\ \emph {et~al.}(2019)\citenamefont {Mook},
  \citenamefont {Henk},\ and\ \citenamefont {Mertig}}]{SM-MookPRB2019}%
  \BibitemOpen
  \bibfield  {author} {\bibinfo {author} {\bibfnamefont {A.}~\bibnamefont
  {Mook}}, \bibinfo {author} {\bibfnamefont {J.}~\bibnamefont {Henk}},\ and\
  \bibinfo {author} {\bibfnamefont {I.}~\bibnamefont {Mertig}},\ }\bibfield
  {title} {\bibinfo {title} {Thermal hall effect in noncollinear coplanar
  insulating antiferromagnets},\ }\href
  {https://doi.org/10.1103/PhysRevB.99.014427} {\bibfield  {journal} {\bibinfo
  {journal} {Phys. Rev. B}\ }\textbf {\bibinfo {volume} {99}},\ \bibinfo
  {pages} {014427} (\bibinfo {year} {2019})}\BibitemShut {NoStop}%
\bibitem [{\citenamefont {D\'{\i}az}\ \emph {et~al.}(2019)\citenamefont
  {D\'{\i}az}, \citenamefont {Klinovaja},\ and\ \citenamefont
  {Loss}}]{SM-diazPRL2019}%
  \BibitemOpen
  \bibfield  {author} {\bibinfo {author} {\bibfnamefont {S.~A.}\ \bibnamefont
  {D\'{\i}az}}, \bibinfo {author} {\bibfnamefont {J.}~\bibnamefont
  {Klinovaja}},\ and\ \bibinfo {author} {\bibfnamefont {D.}~\bibnamefont
  {Loss}},\ }\bibfield  {title} {\bibinfo {title} {Topological magnons and edge
  states in antiferromagnetic skyrmion crystals},\ }\href
  {https://doi.org/10.1103/PhysRevLett.122.187203} {\bibfield  {journal}
  {\bibinfo  {journal} {Phys. Rev. Lett.}\ }\textbf {\bibinfo {volume} {122}},\
  \bibinfo {pages} {187203} (\bibinfo {year} {2019})}\BibitemShut {NoStop}%
\bibitem [{\citenamefont {D\'{\i}az}\ \emph {et~al.}(2020)\citenamefont
  {D\'{\i}az}, \citenamefont {Hirosawa}, \citenamefont {Klinovaja},\ and\
  \citenamefont {Loss}}]{SM-diazPRB2020}%
  \BibitemOpen
  \bibfield  {author} {\bibinfo {author} {\bibfnamefont {S.~A.}\ \bibnamefont
  {D\'{\i}az}}, \bibinfo {author} {\bibfnamefont {T.}~\bibnamefont {Hirosawa}},
  \bibinfo {author} {\bibfnamefont {J.}~\bibnamefont {Klinovaja}},\ and\
  \bibinfo {author} {\bibfnamefont {D.}~\bibnamefont {Loss}},\ }\bibfield
  {title} {\bibinfo {title} {Chiral magnonic edge states in ferromagnetic
  skyrmion crystals controlled by magnetic fields},\ }\href
  {https://doi.org/10.1103/PhysRevResearch.2.013231} {\bibfield  {journal}
  {\bibinfo  {journal} {Phys. Rev. Res.}\ }\textbf {\bibinfo {volume} {2}},\
  \bibinfo {pages} {013231} (\bibinfo {year} {2020})}\BibitemShut {NoStop}%
\bibitem [{\citenamefont {van Hoogdalem}\ \emph {et~al.}(2013)\citenamefont
  {van Hoogdalem}, \citenamefont {Tserkovnyak},\ and\ \citenamefont
  {Loss}}]{SM-VanHoogdalem2013}%
  \BibitemOpen
  \bibfield  {author} {\bibinfo {author} {\bibfnamefont {K.~A.}\ \bibnamefont
  {van Hoogdalem}}, \bibinfo {author} {\bibfnamefont {Y.}~\bibnamefont
  {Tserkovnyak}},\ and\ \bibinfo {author} {\bibfnamefont {D.}~\bibnamefont
  {Loss}},\ }\bibfield  {title} {\bibinfo {title} {{Magnetic texture-induced
  thermal Hall effects}},\ }\href {https://doi.org/10.1103/PhysRevB.87.024402}
  {\bibfield  {journal} {\bibinfo  {journal} {Physical Review B}\ }\textbf
  {\bibinfo {volume} {87}},\ \bibinfo {pages} {024402} (\bibinfo {year}
  {2013})}\BibitemShut {NoStop}%
\bibitem [{\citenamefont {Z{\'a}zvorka}\ \emph {et~al.}(2019)\citenamefont
  {Z{\'a}zvorka}, \citenamefont {Jakobs}, \citenamefont {Heinze}, \citenamefont
  {Keil}, \citenamefont {Kromin}, \citenamefont {Jaiswal}, \citenamefont
  {Litzius}, \citenamefont {Jakob}, \citenamefont {Virnau}, \citenamefont
  {Pinna}, \citenamefont {Everschor-Sitte}, \citenamefont {R{\'o}zsa},
  \citenamefont {Donges}, \citenamefont {Nowak},\ and\ \citenamefont
  {Kl{\"a}ui}}]{SM-Zazvorka2019}%
  \BibitemOpen
  \bibfield  {author} {\bibinfo {author} {\bibfnamefont {J.}~\bibnamefont
  {Z{\'a}zvorka}}, \bibinfo {author} {\bibfnamefont {F.}~\bibnamefont
  {Jakobs}}, \bibinfo {author} {\bibfnamefont {D.}~\bibnamefont {Heinze}},
  \bibinfo {author} {\bibfnamefont {N.}~\bibnamefont {Keil}}, \bibinfo {author}
  {\bibfnamefont {S.}~\bibnamefont {Kromin}}, \bibinfo {author} {\bibfnamefont
  {S.}~\bibnamefont {Jaiswal}}, \bibinfo {author} {\bibfnamefont
  {K.}~\bibnamefont {Litzius}}, \bibinfo {author} {\bibfnamefont
  {G.}~\bibnamefont {Jakob}}, \bibinfo {author} {\bibfnamefont
  {P.}~\bibnamefont {Virnau}}, \bibinfo {author} {\bibfnamefont
  {D.}~\bibnamefont {Pinna}}, \bibinfo {author} {\bibfnamefont
  {K.}~\bibnamefont {Everschor-Sitte}}, \bibinfo {author} {\bibfnamefont
  {L.}~\bibnamefont {R{\'o}zsa}}, \bibinfo {author} {\bibfnamefont
  {A.}~\bibnamefont {Donges}}, \bibinfo {author} {\bibfnamefont
  {U.}~\bibnamefont {Nowak}},\ and\ \bibinfo {author} {\bibfnamefont
  {M.}~\bibnamefont {Kl{\"a}ui}},\ }\bibfield  {title} {\bibinfo {title}
  {Thermal skyrmion diffusion used in a reshuffler device},\ }\href
  {https://doi.org/10.1038/s41565-019-0436-8} {\bibfield  {journal} {\bibinfo
  {journal} {Nature Nanotechnology}\ }\textbf {\bibinfo {volume} {14}},\
  \bibinfo {pages} {658} (\bibinfo {year} {2019})}\BibitemShut {NoStop}%
\bibitem [{\citenamefont {Raju}\ \emph {et~al.}(2021)\citenamefont {Raju},
  \citenamefont {Petrović}, \citenamefont {Yagil}, \citenamefont {Denisov},
  \citenamefont {Duong}, \citenamefont {G\"{o}bel}, \citenamefont
  {Şaşıoğlu}, \citenamefont {Auslaender}, \citenamefont {Mertig},
  \citenamefont {Rozhansky},\ and\ \citenamefont {Panagopoulos}}]{SM-Raju2021}%
  \BibitemOpen
  \bibfield  {author} {\bibinfo {author} {\bibfnamefont {M.}~\bibnamefont
  {Raju}}, \bibinfo {author} {\bibfnamefont {A.~P.}\ \bibnamefont {Petrović}},
  \bibinfo {author} {\bibfnamefont {A.}~\bibnamefont {Yagil}}, \bibinfo
  {author} {\bibfnamefont {K.~S.}\ \bibnamefont {Denisov}}, \bibinfo {author}
  {\bibfnamefont {N.~K.}\ \bibnamefont {Duong}}, \bibinfo {author}
  {\bibfnamefont {B.}~\bibnamefont {G\"{o}bel}}, \bibinfo {author}
  {\bibfnamefont {E.}~\bibnamefont {Şaşıoğlu}}, \bibinfo {author}
  {\bibfnamefont {O.~M.}\ \bibnamefont {Auslaender}}, \bibinfo {author}
  {\bibfnamefont {I.}~\bibnamefont {Mertig}}, \bibinfo {author} {\bibfnamefont
  {I.~V.}\ \bibnamefont {Rozhansky}},\ and\ \bibinfo {author} {\bibfnamefont
  {C.}~\bibnamefont {Panagopoulos}},\ }\bibfield  {title} {\bibinfo {title}
  {Colossal topological hall effect at the transition between isolated and
  lattice-phase interfacial skyrmions},\ }\bibfield  {journal} {\bibinfo
  {journal} {Nature Communications}\ }\textbf {\bibinfo {volume} {12}},\ \href
  {https://doi.org/10.1038/s41467-021-22976-6} {10.1038/s41467-021-22976-6}
  (\bibinfo {year} {2021})\BibitemShut {NoStop}%
\bibitem [{\citenamefont {Gruber}\ \emph {et~al.}(2025)\citenamefont {Gruber},
  \citenamefont {Roth{\"o}rl}, \citenamefont {Fr{\"o}hlich}, \citenamefont
  {Brems}, \citenamefont {Kammerbauer}, \citenamefont {Syskaki}, \citenamefont
  {Jefremovas}, \citenamefont {Krishnia}, \citenamefont {Sudb{\o}},
  \citenamefont {Virnau},\ and\ \citenamefont {Kl{\"a}ui}}]{SM-Gruber2025}%
  \BibitemOpen
  \bibfield  {author} {\bibinfo {author} {\bibfnamefont {R.}~\bibnamefont
  {Gruber}}, \bibinfo {author} {\bibfnamefont {J.}~\bibnamefont {Roth{\"o}rl}},
  \bibinfo {author} {\bibfnamefont {S.~M.}\ \bibnamefont {Fr{\"o}hlich}},
  \bibinfo {author} {\bibfnamefont {M.~A.}\ \bibnamefont {Brems}}, \bibinfo
  {author} {\bibfnamefont {F.}~\bibnamefont {Kammerbauer}}, \bibinfo {author}
  {\bibfnamefont {M.-A.}\ \bibnamefont {Syskaki}}, \bibinfo {author}
  {\bibfnamefont {E.~M.}\ \bibnamefont {Jefremovas}}, \bibinfo {author}
  {\bibfnamefont {S.}~\bibnamefont {Krishnia}}, \bibinfo {author}
  {\bibfnamefont {A.}~\bibnamefont {Sudb{\o}}}, \bibinfo {author}
  {\bibfnamefont {P.}~\bibnamefont {Virnau}},\ and\ \bibinfo {author}
  {\bibfnamefont {M.}~\bibnamefont {Kl{\"a}ui}},\ }\bibfield  {title} {\bibinfo
  {title} {Real-time observation of topological defect dynamics mediating
  two-dimensional skyrmion lattice melting},\ }\href
  {https://doi.org/10.1038/s41565-025-01977-2} {\bibfield  {journal} {\bibinfo
  {journal} {Nature Nanotechnology}\ }\textbf {\bibinfo {volume} {20}},\
  \bibinfo {pages} {1405} (\bibinfo {year} {2025})}\BibitemShut {NoStop}%
\bibitem [{\citenamefont {Ge}\ \emph {et~al.}(2023)\citenamefont {Ge},
  \citenamefont {Roth{\"o}rl}, \citenamefont {Brems}, \citenamefont {Kerber},
  \citenamefont {Gruber}, \citenamefont {Dohi}, \citenamefont {Kl{\"a}ui},\
  and\ \citenamefont {Virnau}}]{SM-Ge2023}%
  \BibitemOpen
  \bibfield  {author} {\bibinfo {author} {\bibfnamefont {Y.}~\bibnamefont
  {Ge}}, \bibinfo {author} {\bibfnamefont {J.}~\bibnamefont {Roth{\"o}rl}},
  \bibinfo {author} {\bibfnamefont {M.~A.}\ \bibnamefont {Brems}}, \bibinfo
  {author} {\bibfnamefont {N.}~\bibnamefont {Kerber}}, \bibinfo {author}
  {\bibfnamefont {R.}~\bibnamefont {Gruber}}, \bibinfo {author} {\bibfnamefont
  {T.}~\bibnamefont {Dohi}}, \bibinfo {author} {\bibfnamefont {M.}~\bibnamefont
  {Kl{\"a}ui}},\ and\ \bibinfo {author} {\bibfnamefont {P.}~\bibnamefont
  {Virnau}},\ }\bibfield  {title} {\bibinfo {title} {Constructing
  coarse-grained skyrmion potentials from experimental data with {I}terative
  {B}oltzmann {I}nversion},\ }\href
  {https://doi.org/10.1038/s42005-023-01145-9} {\bibfield  {journal} {\bibinfo
  {journal} {Communications Physics}\ }\textbf {\bibinfo {volume} {6}},\
  \bibinfo {pages} {30} (\bibinfo {year} {2023})}\BibitemShut {NoStop}%
\end{thebibliography}

%

\end{document}